%% file: main.tex
\documentclass{article}
\input{preamble}
\usepackage{graphicx} 
\title{Private and Robust Algorithms on Turnstile Streams}

\author{%
  Edith Cohen\thanks{Google Research and Tel Aviv University.
    \texttt{edith@cohenwang.com}}
  \and
  Elena Gribelyuk\thanks{Princeton University.
   \texttt{eg5539@princeton.edu}}
  \and
  Pasin Manurangsi\thanks{Google Research.
    \texttt{pasin@google.com}}
  \and
  Uri Stemmer\thanks{Tel Aviv University and Google Research.
    \texttt{u@uri.co.il}}%
}
\date{\today}

\begin{document}
\maketitle
\begin{abstract}
   We study differentially private and adaptively robust algorithms in the turnstile streaming model, where elements from an underlying universe $[n]$ may be inserted or deleted throughout a stream of length $m = \poly(n)$. For the private distinct elements problem, recent work achieved $\polylog(m)$ multiplicative error and $\polylog(m)$ additive error, and the same techniques were then used to design an algorithm with $(1+\alpha)$-multiplicative error and $\polylog(m)$ additive error for $F_2$ estimation \cite{aamandCS26}. Before this, all known algorithms suffered $\poly(m)$ additive error. However, both of these algorithms are based on linear sketches and rely on \textit{persistent randomness}, thus making them inherently vulnerable under adaptively chosen stream updates. 

   To overcome this obstacle, we present the first adaptively robust algorithms which achieve event-level differential privacy under continual release and maintain sublinear space in the adaptive setting. Our framework applies broadly to any function $f$ which admits a classical linear sketch, satisfies an approximate triangle inequality, and has small sensitivity. Concretely, for any such $f$, we obtain a continual release algorithm with any $\omega(1)$ multiplicative error and $\O{n^{o(1)}}$ additive error using $\tO{n^{o(1)} \cdot S(n)}$ bits of space, where $S$ is the space required to approximate $f$ non-robustly. In particular, this yields the first adaptively robust and private turnstile algorithms for $L_p$ norms for $p \geq 1$ and $F_p$ moments for $0 \leq p < 1$.
\end{abstract}

\section{Introduction}
Over the last few decades, the streaming model has emerged as a popular computational model to analyze datasets which are too large to be stored in local memory. In this setting, updates to the underlying dataset arrive one at a time, and the task of the algorithm is to compute or approximate a statistic of the dataset while maintaining a summary data structure which uses space sublinear in the stream length $m$ and universe size $n$. Specifically, the data stream consists of $m$ updates $u_t = (a_t,\Delta_t)$ to an underlying frequency vector $\bx \in \mathbb{R}^n$, where $a_t \in [n]$ is an index and $\Delta_t \in \{1, -1\}$ denotes an increment or decrement to $x_{a_t}$. This implicitly defines the intermediate frequency vector $\bx^{(t)}$ at each time $t \in [m]$, where $\bx^{(t)}_{i} = \sum_{s \leq t : a_{s} = i} \Delta_{s}$ for each index $i \in [n]$. As the streaming model provides a realistic model for many real-world systems, streaming algorithms have been deployed for monitoring network traffic, internet search logs, social network activity, and financial markets, among other applications.

Streaming algorithms are typically designed and analyzed under the assumption that the input stream is fixed in advance and independent of the internal parameters of the algorithm. Unfortunately, this assumption is not satisfied in many real-world applications, where the input sequence to the system may be generated based on previous outputs of the system. For instance, in iterative methods such as gradient descent, future updates depend on previous values of the loss function, and future queries to a database likely depend on the outcomes of previous queries. 

\paragraph{Adversarially Robust Streaming.} To model the effect of adaptivity on small space randomized algorithms, in recent years there have been numerous works studying the power and limitations of streaming algorithms under \textit{adaptive} updates, where future updates may depend on previous responses of the algorithm \cite{Ben-EliezerJWY22,Ben-EliezerY20, HassidimKMMS20, BenEliezerSO25, CohenLNSSS22, AhmadianCohen2024, CohenNSSS24, GribelyukLWYZ24, GribelyukLWYZ25}. This paradigm has previously been studied in other contexts, such as dynamic graph algorithms \cite{Wajc20, BeimelKMNSS22, AlokhinaB24}, statistical queries in adaptive data analysis \cite{HardtU14, DworkFHPRR15}, and adversarial machine learning \cite{GoodfellowSS14, HuangPGDA17, AthalyeEIK18}.

\begin{definition}[Adversarially Robust Streaming \cite{Ben-EliezerJWY22}]
    Let $f: \mathbb{R}^n \rightarrow \mathbb{R}$ be a fixed function, and let $\bx^{(t)}$ denote the frequency vector before time $t \leq m$. A streaming algorithm $\calA$ is adversarially robust if, for any accuracy parameter $\rho \in (0,1)$, failure probability $\delta \in (0,1)$, and an adaptively chosen stream of length $m = \poly(n)$, the algorithm satisfies the following guarantee: with probability $1-\delta$, for all $t \in [m]$, $\calA$ outputs an estimate $Z_t$ such that 
    \[|Z_t - f(\bx^{(t)})| \leq \rho f(\bx^{(t)}).\]
\end{definition}

Alternatively, we may view the adversarially robust streaming model as a two-party game between the computationally-unbounded adaptive adversary and the streaming algorithm:

\begin{enumerate}
    \item At each $t \in [m]$, the adversary selects an update $u_t$ to insert into the stream.
    \item The algorithm $\calA$ receives $u_t$, updates its internal state, and returns a current estimate $Z_t$ for the statistic $f(\bx^{(t)})$.
    \item The adversary records the algorithm's response $Z_t$ and selects the next stream update based on the entire transcript of previous updates $\{u_i\}_{i \leq t}$ and algorithm responses $\{Z_i\}_{i \leq t}$ observed thus far. 
\end{enumerate}

Since the adversarially robust streaming model was first defined, there has been significant progress in identifying new algorithmic constructions which maintain small space under adaptive updates, as well as showing strong space lower bounds against specific classes of algorithms in the adaptive setting. For insertion-only streams, where $\Delta_t = 1$ for all $t \in [m]$, \cite{Ben-EliezerJWY22} gave a robustification framework which converts any classical streaming algorithm into an adversarially robust algorithm for the same task, while incurring only $\O{\frac{1}{\rho} \log m}$ overhead in the space complexity. This was subsequently improved by \cite{HassidimKMMS20} and \cite{WoodruffZ21}, and the latter work showed that for a large class of estimation problems including frequency moments $F_p$ \footnote{The $F_p$ moment of a frequency vector $\bx$ is defined as $F_p := \sum_{i \in [n]} |x_i|^p$. For $p = 0$, the $F_0$ moment represents the number of distinct elements in the stream, i.e. $F_0 = |\{i \in [n] : x_i \not = 0 \}|$.}, essentially no space overhead is necessary compared to non-robust algorithms. On the other hand, the situation for insertion-deletion streams was much less clear until very recently. For central streaming problems such as counting distinct elements and $F_2$ moment estimation, all known streaming algorithms used space \textit{polynomial} in the stream length $m$ \cite{Ben-EliezerJWY22, HassidimKMMS20, Ben-EliezerEO22}. The recent works of \cite{GribelyukLWYZ26a, GribelyukLWYZ26b} gave the first $\polylog(n)$ space streaming algorithms for $F_p$ moment estimation under adaptive updates for $p \in [0,2]$, as well as for any function that satisfies an approximate triangle inequality, circumventing known lower bounds for linear sketches\footnote{A linear sketch is an algorithm that samples a sketch matrix $\bA \in \mathbb{R}^{r \times n}$ for $r = o(n)$, and maintains $\bA \bx$ throughout the stream. Upon being queried, the algorithm returns $f(\bA \bx)$ for some post-processing function $f$.}\cite{GribelyukLWYZ24, CohenNSSS24, GribelyukLWYZ25}.
 
\paragraph{Differential Privacy under Continual Observation.}

A parallel line of work has studied differential privacy under continual observation \cite{DworkNPR10, ChanSS11, FichtenbergerHO21, HenzingerSS24, RaskhodnikovaSteiner24, AryanfardHSS26}, where the input stream consists of updates $u_t$ which arrive sequentially, and the algorithm must output an estimate $f(\bx^{(t)})$ at each time $t \in [m]$ while ensuring that the entire transcript of outputs is $(\eps, \delta)$-differentially private with respect to neighboring input sequences. For \textit{event-level} privacy, given a stream $\pi = (u_1, \ldots, u_m)$, $\pi' =  (u_1', \ldots , u_m')$ is a neighboring input stream if $u_t = u_t'$ for all $t \in [m]$ except for a single step $t = t^*$, where $u_{t^*}$ is replaced by $\bot$ (no update). This privacy guarantee is desirable in various real-time monitoring systems, such as the ``popular times'' feature in Google Maps, which predicts the busiest time for a particular location while guaranteeing privacy for visitors \cite{populartimes}.

As in adversarially robust streaming, the situation for differentially private algorithms differs dramatically depending on whether the stream is insertion-only or turnstile. For insertion-only streams, \cite{EpastoMMMVZ23} gave event-level DP algorithms achieving $(1+\rho)$ relative-error and $\poly\left( \log m, \frac{1}{\rho}\right)$ additive error for $F_p$ moment estimation for $p \geq 0$ using $\poly\left(\log n, \frac{1}{\rho}\right) \cdot \max\left(1, n^{1-2/p}  \right)$ bits of space; this is nearly-optimal up to $\poly\left(\log n, \frac{1}{\rho}\right)$ factors in the space, even for non-private streaming algorithms. However, for insertion-deletion streams, the situation was much more pessimistic until recently. For counting distinct elements, \cite{JKRSS23} showed that any private turnstile algorithm in the continual release model requires $\Omega(m^{1/4})$ additive error. On the other hand, \cite{CummingsEMMOZ25} gave an $\tO{m^{1/3}}$\footnote{Throughout, we write $\tO{f}$ to denote $\O{f \polylog(f)}$.} space algorithm which achieves $(1+\rho)$ multiplicative error and $\tO{m^{1/3}}$ additive error. Very recently, the work of \cite{aamandCS26} broke the polynomial additive-error barrier and designed an algorithm for $F_0$ estimation which achieves $\poly\left(\log m, \frac{1}{\rho}\right)$ multiplicative error and $\polylog(m)$ additive error in the continual release model, with space linear in the stream length $m$. By applying similar techniques, they also obtain a $\polylog(n)$ space algorithm with $(1+\alpha)$-multiplicative error and $\polylog(m)$ additive error for event-level DP $F_2$ estimation \cite{aamandCS26}.

\paragraph{Combining Privacy and Adaptive Robustness.}
Designing sublinear space algorithms which maintain privacy under adaptivity is not only an interesting algorithmic question which serves to unify techniques developed in disparate areas of theoretical computer science, but also a necessary requirement in real-world systems which are inherently adaptive. To this end, \cite{JainRSS2023} formalized the \textit{adaptive} continual observation model, where updates may be chosen based on prior responses of the algorithm, and the algorithm must still guarantee event-level privacy. Although their work gave algorithms for functions $f$ with small $\ell_2$ sensitivity in the adaptive continual release setting, their algorithms all incur polynomial additive error in the stream length $m$ and use space linear in the input size. Also, a recent work \cite{CohenGNS26} designed a robust and event-level differentially private algorithm for $F_0$ estimation which achieves $(1+\rho)$ multiplicative and $\polylog(m)$ additive errors in the \textit{resettable} streaming model, where element frequencies may be increased or reset to $0$. However, their approach does not translate to the general turnstile setting, even if the algorithm may use unlimited space. We note that while the privacy guarantees of some DP algorithms may naturally translate to the adaptive setting, often the utility guarantees of those algorithms do not hold under adaptivity due to algorithmic limitations: for instance, while the recent improvement of \cite{aamandCS26} gave algorithms for $F_0$ and $F_2$ with polylogarithmic additive error, their algorithms are based on randomized linear sketches, which are known to be vulnerable under adaptive updates in streaming \cite{CohenNSSS24, GribelyukLWYZ25}. 


On the other hand, \cite{BunGW26} showed an explicit separation between the oblivious and adaptive continual observation settings by exhibiting a search problem for which there exists an $(\eps, 0)$-DP oblivious algorithm which remains correct for exponentially many queries, while any $(\eps, \delta)$-DP algorithm in the adaptive setting fails to be accurate after only a \textit{constant} number of queries. Consequently, this means that any algorithmic framework for adaptive continual release algorithms cannot apply broadly to arbitrary functions, but rather must utilize particular property of the function class. In a follow-up work, \cite{LiWY26}
further showed that the \MinSelect problem admits an event-level DP algorithm with $\polylog(m)$ additive error in the oblivious setting, while any private algorithm in the presence of an adaptive adversary must incur $\poly(m)$ additive error. 

This motivates the central question that we study in this work: 
\begin{quote}
    Can we design \textit{sublinear} space streaming algorithms for common estimation problems which are both robust under adaptive updates and event-level differentially private, with \textit{sublinear} additive error?
\end{quote}

\subsection{Main Results}

We answer the above question in the affirmative and give a general algorithmic framework that applies to any symmetric function $f$ which satisfies $f(\mathbf0) = 0$, has an approximate triangle inequality, and admits a classical linear sketch. Before formally stating our result, we briefly define the error guarantee which we aim for in the continual observation setting.\footnote{
For notational convenience, we say an algorithm $\calA$ which outputs a $(\alpha, \beta)$-approximation at all steps $t \in [m]$ with probability $1-\eta$ satisfies the $(\alpha, \beta, \eta)$-approximation guarantee.
}

\begin{definition}[$(\alpha, \beta)$-approximation for continual release]
Let $f: \mathbb{R}^n \rightarrow \mathbb{R}$ be a fixed function, and let $\bx^{(t)}$ be the frequency vector of the stream before time $t \in [m]$. Let $Z_t$ denote the output of the algorithm for $t \in [m]$. Then, a streaming algorithm $\calA$ satisfies the $(\alpha, \beta)$-approximation guarantee if, with probability $1-\eta$, $\calA$ returns $Z_t$ satisfying

\[f(\bx^{(t)}) - \beta \leq Z_t \leq \alpha \cdot f(\bx^{(t)}) + \beta \]

for all $t \in [m]$.
\end{definition}

Our algorithm can be tuned to return estimates with any $\omega(1)$ multiplicative error while still achieving $\tO{n^{o(1)}}$ additive error, as stated below. 

\begin{restatable}[Private and Robust Algorithm]{theorem}{thmgeneralframework}
Let $f$ be any symmetric function satisfying the $\gamma$-approximate triangle inequality, which admits a $(1+\rho)$-approximate sketch in the classical streaming model with $S(\rho, n)$ bits of space and has global sensitivity $\Delta_f$.
    Given any privacy parameters $\eps> 0$ and $\delta > 2^{-m}$, accuracy parameters $\alpha \geq \omega(1)$, $\beta \geq \tO{n^{o(1)} \cdot \frac{\Delta_f \log(\log(1/\eta)/\delta)\log(1/\eta) }{\eps} \cdot \polylog n }$, and failure probability $\eta > 0$, there exists an adversarially robust insertion-deletion streaming algorithm on a stream of length $m$ satisfying the following:
    
    \begin{enumerate}\label{thm:main}
        \item \textbf{Accuracy:} With high probability, the algorithm outputs an $(\alpha, \beta)$-approximation to $f(\bx^{(t)})$ at each time $t \in [m]$.
        \item \textbf{Privacy:} The output transcript produced by the algorithm is event-level $(\eps, \delta)$-DP.
        \end{enumerate} 
    
    For $m = \poly(n)$, the algorithm uses $S(\rho', n) \cdot n^{o(1)} \poly(\log n, \log 1/\eta, \log 1/\delta)$ bits of space, where $\rho' = \O{\frac{\eps \rho}{\log\left(\frac{\log(1/\eta)}{\delta}\right) \log(1/\eta)}}$. Concretely, we can set $\rho \in (0,1)$ to be a small constant.
\end{restatable}

We note that the structure of our private algorithm is inspired by the recent adversarially robust algorithm of \cite{GribelyukLWYZ26a}, which, informally speaking, limits the number of \textit{re-computations} performed by each portion of the algorithm. As a direct corollary, we obtain the first private and robust streaming algorithms which use sublinear space and additive error for a variety of estimation tasks under adaptive updates, such as $F_p$ moments for $p\in [0,1]$, $L_p$ norms for $p \geq 1$, and Bernstein statistics. In fact, our algorithm satisfies the stronger privacy guarantee which holds even against an adaptive privacy adversary. Also, as the $F_0$ algorithm of \cite{aamandCS26} in the general turnstile model requires $\poly(m)$ space, our algorithm is the first sublinear space algorithm for private $F_0$ estimation which has sublinear additive error in the universe size $n$ \footnote{While the private $F_0$ algorithm of \cite{CummingsEMMOZ25} uses $\tO{m^{1/3}}$ space and has $\tO{m^{1/3}}$ additive error, we note that for a stream of length $m = \poly(n)$, this is not necessarily sublinear in universe size $n$.}. 

\begin{theorem}[Private and Robust $F_p$ moments, $L_p$ norms, and Bernstein functions ]
    Given privacy parameters $\eps >0$ and $\delta > 2^{-m}$, accuracy parameters $\alpha \geq \omega(1)$ and $\beta = \tO{n^{o(1)}}$, and failure probability $\gamma > 0$, there exists an adversarially robust insertion-deletion streaming algorithm on a stream of length $m$ which satisfies the following:

    \begin{enumerate}
        \item \textbf{Accuracy:} With probability $1-\gamma$, the algorithm returns an estimate with $\alpha = \omega(1)$ multiplicative error and $\beta = \tO{n^{o(1)}}$ additive error at each time $t \in [m]$. For Bernstein functions $g$, the additive error also scales linearly with global sensitivity $\Delta_g$.
        \item \textbf{Privacy: } The output transcript of the algorithm is $(\eps, \delta)$ event-level DP in the adaptive continual release model.
    \end{enumerate}

       Let $m = \poly(n)$ be the stream length. For $F_p$ moments for $p \leq 1$, $L_p$ norms for $p \in [1, 2]$, and Bernstein functions, the algorithm uses \[\poly\left( \frac{1}{\eps}, \log\left(\frac{1}{\delta}\right), \log\left(\frac{1}{\gamma}\right), \log n, n^{o(1)} \right)\] bits of space. For $L_p$ norms for $p > 2$, the algorithm uses
\[\poly\left( \frac{1}{\eps}, \log\left(\frac{1}{\delta}\right), \log\left(\frac{1}{\gamma}\right), \log n \right) \cdot n^{1-2/p + o(1)}\] bits of space.

\end{theorem}

\begin{table*}[t]
\centering
\tablelab{tab:continual:comparison}

\small
\setlength{\tabcolsep}{2.4pt}
\renewcommand{\arraystretch}{1.08}

\begin{tabular}{
l
>{\centering\arraybackslash}p{2.25cm}
c
c
c
c
>{\centering\arraybackslash}p{2.25cm}
}
\toprule
\textbf{Source}
& \textbf{Problem}
& \textbf{Mult.}
& \textbf{Add.}
& \textbf{Space}
& \textbf{Adversary}
& \textbf{Model / Notes} \\
\midrule

\cite{JainRSS23}
& Small-$\ell_2$ sensitivity $f$
& $1$
& $\widetilde{O}(m^{1/3})$
& $O(m)$
& Adaptive
& Event-level, insertion-only \\

\cite{CummingsEMMOZ25}
& $F_0$
& $1+\rho$
& $\widetilde{O}(m^{1/3})$
& $\widetilde{O}_{\rho}(m^{1/3})$
& Oblivious
& General turnstile \\

\cite{JainRSS23}
& $F_0$
& $1$
& $\widetilde{\Omega}(m^{1/4})$
& --
& Oblivious
& Lower bound \\

\cite{EpastoMMMVZ23}
& $F_p,\ p\geq 0$
& $1+\rho$
& $\operatorname{polylog}(mn)$
& $\tO{\max\{1,n^{1-2/p}\}}$
& Oblivious
& Insertion-only \\

\cite{aamandCS26}
& $F_0$
& $O(\log^2 m)$
& $O(\log^2 m)$
& $O(\log n\,\log^2 m)$
& Oblivious
& Strict turnstile \\

\cite{aamandCS26}
& $F_0$
& $O(\log^{10} m)$
& $O(\log^{10} m)$
& $\operatorname{poly}(m)$
& Oblivious
& General turnstile \\

\cite{aamandCS26}
& $F_2$
& $1+\rho$
& $\dfrac{\operatorname{polylog}(m,\alpha,\delta)}
        {\varepsilon^2\rho^3}$
& $\operatorname{polylog}(m)/\rho^2$
& Oblivious
& General turnstile \\

\midrule

\textbf{Our algorithm}
& Approximate $\triangle$-inequality
& $\omega(1)$
& $\tO{n^{o(1)}}$
& $\tO{n^{o(1)}} \cdot 
S\!\left(
\frac{\rho\varepsilon}{\log(1/\delta)},n
\right)$
& Adaptive
& General turnstile \\

\bottomrule
\end{tabular}

\caption{Comparison of differentially private continual-observation algorithms.
Here, $m$ denotes the stream length, $n$ the universe size, and
$S(\rho,n)$ denotes the non-robust space for computing a function $f$.
All results are for event-level privacy unless stated otherwise. We assume that $m = \poly(n)$ throughout. For our algorithm we set $\rho = \O{1}$ to be a small constant.}
\end{table*}

For $p > 2$, our $L_p$ norm estimation algorithms are nearly-optimal, as estimating norms for $p > 2$ requires $\Omega\left(\frac{1}{\eps^2 }n^{1-2/p}\right)$ bits of space even in the standard streaming model \cite{ChakrabartiR12, Ganguly12}.

\subsection{Technical Overview}

Before we describe our algorithm for turnstile streams, we first illustrate the core insights behind our approach by giving an alternative robust and private algorithm for any monotone function $f$ which satisfies $f(\mathbf{0}) = 0$ in the \textit{insertion-only} setting. While this algorithm for the simpler insertion-only setting combines several known techniques in the differential privacy and streaming literature, to our knowledge it has not been formally stated prior to our work.\footnote{We note that a recent concurrent work \cite{GogateTZ26} independently presents a sketch switching-based private continual release algorithm for any monotone statistic in the insertion-only streaming setting, although their focus is on designing private continual release algorithms for a large class of problems rather than achieving both adaptive robustness and privacy in small space. }

\subsubsection{Warm up: Insertion-only Streams} A classical approach to design adversarially robust streaming algorithms is the \textit{sketch switching} technique of \cite{Ben-EliezerJWY22}. Specifically, the algorithm initializes $\lambda = \O{\log_{1+\rho} m}$ independent classical sketches $\calA_1, \ldots, \calA_{\lambda}$ for a particular estimation function $f(\cdot)$, and maintains a single \textit{active} copy $\calA_{c}$ at any given time, starting with $c = 1$. Then, for each time $t \in [m]$, the algorithm receives an update $u_t = (a_t, \Delta_t)$ and updates each copy $\calA_i$ for $i \in[\lambda]$. Let $v \gets \calA_c$ be the estimate produced by the active copy when $\calA_c$ first became active. To return an estimate, the algorithm simply checks whether $v \in (1\pm \rho/2) \cdot \calA_{c+1}$: if this condition holds, the algorithm returns $v$, and otherwise it releases a fresh estimate from $v \gets \calA_{c+1}$ and sets $\calA_{c+1}$ to be the current active instance. Informally speaking, the adversarial robustness of each $\calA_{i}$ follows from the fact that at any time $t$ before $\calA_i$ is activated, the input stream to $\calA_{i}$ depends only on the outputs of $\calA_1, \ldots, \calA_{i-1}$, which have completely independent randomness. As the algorithm simply maintains $\lambda$ independent sketches, the algorithm uses $\O{\lambda \cdot \textrm{Space}(\calA_1)}$ bits of memory.

Now, we describe a natural way to privatize the robust algorithm described above. Note that the algorithm involves exactly two operations, which should each be privatized:

\begin{enumerate}
    \item Each released value $v$ should itself be differentially-private with respect to the substream until the current time $t$.
    \item Each comparison $v \in (1\pm\rho/2) \cdot \calA_{c+1}$ should be differentially private.
\end{enumerate}  

To this end, we simply instantiate each $\calA_i$ as a single-release DP algorithm via \cite{BlockiGMZ23}, which provides a general framework to convert any non-private streaming algorithm for a low-sensitivity function $f$ to an $(\eps, \delta)$-DP algorithm, with a small overhead in the space and $\polylog(n)$ additive error. Also, we observe that each estimate \[\calE_1 = v-(1+\rho/2) \cdot \calA_{c+1}\] and \[\calE_2 = v - (1-\rho/2)\cdot \calA_{c+1}\] is itself $(2\eps, 2\delta)$-DP by basic composition. Thus, it suffices for us to show that the total privacy cost of all $m$ comparisons over the course of the stream only scales with the number of times that the comparison is \textit{not} satisfied. \footnote{Unlike the setting for applying the Sparse Vector Technique, each $\calA_i$ provides an approximation of the statistic $f(\bx^{(t)})$.}
To show this, we adopt the \textit{target charging technique} \cite{CohenLyu23}. In particular, the algorithm produces a  transcript $\calT$ of symbols $\{\top, \bot\}^m$, where $\top$ denotes the event that $\calE_1 > 0$ or $\calE_2 < 0$ and $\bot$ indicates the complement event. Since the target event $\top$ occurs at most $\lambda$ times throughout the stream of length $m = \poly(n)$, we can conclude that the total privacy cost is $\eps_{\textrm{total}} = \lambda \cdot \eps $ overall. On the other hand, the failure probability $\delta$ is incurred for each of the $m$ tests, so $\delta_{\textrm{total}} = m \cdot \delta$. As the additive error scales with $\log(1/\delta_{\textrm{total}})$, this still results in only $\polylog(m)$ additive error overall.

\subsubsection{Private and Robust Turnstile Streaming}
To generalize the ideas above to the turnstile setting, we need to devise a re-computation strategy which limits the number of times that a fresh estimate which depends on any update $u_t$ is reported. Importantly, note that in the turnstile setting, the number of instances $\lambda$ needed to implement the previous approach scales as $\lambda = \Theta(m)$, where $m = \poly(n)$ is the stream length. Not only does this result in prohibitively large space $\Omega(m)$, but also the number of private releases scales with $\Theta(m)$, resulting in polynomial additive error. Thus, to circumvent this barrier in the turnstile setting, we adopt techniques from the recent work of \cite{GribelyukLWYZ26a}, which gave the first sublinear-space algorithms for a variety of problems in the turnstile streaming model under adaptive updates. Below, we will first give an overview of their robust algorithm for symmetric functions with approximate triangle inequality; later, we describe our techniques for the final private continual release algorithm. 

\paragraph{Robust algorithm.}
Consider any symmetric function $f$ such that $f(\mathbf{0}) = 0$, $f$ admits a classical linear sketch, and satisfies 

\[f(\bx - \bz)\leq \gamma\left(f(\bx - \by) + f(\by - \bz)\right).\]

At a high-level, the algorithm of \cite{GribelyukLWYZ26a} protects its internal randomness from the adversary by introducing new randomness during the execution of the algorithm. Specifically, let $\bA$, $\bB$ be linear sketches for $f$, and suppose the frequency vector $\bx$ is decomposed as $\bx = \bz + \bq$, where $\bz$ is sketched by $\bA \bz$ and $\bq$ is sketched by an independent sketch $\bB \bq$. Also, the algorithm maintains $\bA(\bz + \bq)$ in the background. For now, let us focus on bounding the total number of adaptive interactions between the adversary and sketch $\bA$. Intuitively, the key idea is that while  $\bB \bz$ is not known, the algorithm can iteratively \textit{learn} $\bB \bz'$ for some $\bz' \approx \bz$, and eventually ``switch'' to using $\bB$.
To this end, the algorithm is centered around three components:

\begin{itemize}
    \item The \textit{estimator} for $f(\bz + \bq)$ computes an approximation of $f(\bz - \bz') + f(\bz' + \bq)$, where $\bz'$ is precisely the negation of the last suffix for which the estimator was not accurate. Note that $f(\bz - \bz')$ is estimated using $\bA$ and $f(\bz' + \bq)$ is computed using $\bB$, as above.
    \item The \textit{corrector} sketch maintains an estimate of $f(\bz + \bq)$ using $\bA$. At each time, the corrector checks whether the current estimate satisfies \[f(\bz - \bz') + f(\bz' + \bq) \in \Big[f(\bz + \bq), \kappa \cdot f(\bz + \bq)  \Big]\]

    where $\kappa \approx \O{\gamma}$ is a fixed constant multiplicative-error. If this estimator is accurate, then an estimate of $f(\bz - \bz') + f(\bz' + \bq)$ will be released. Otherwise, the algorithm updates the iterate $\bz'$ and releases an estimate of $f(\bz + \bq)$ using $\bA$.
    \item The \textit{learner} maintains the iterate $\bz'$: when the estimator $f(\bz - \bz') + f(\bz' + \bq)$ is not accurate, we set $\bz' = -\bq$. We emphasize that all vectors are updated and maintained in the sketch space.
\end{itemize}

Importantly, \cite{GribelyukLWYZ26a} shows that  the value of $f(\bz - \bz')$ \textit{decreases} by a constant factor every time that $\bz'$ is updated. Since the value of $f(\bz)$ is bounded by $\poly(n)$, this implies that the learner will only update $\bz'$ at most $\O{\log m}$ times throughout the stream of length $m$. At this point, one can apply standard robustification techniques (i.e. sketch switching) to ensure that $\bA$ is correct for $\O{\log m}$ adaptive queries. Finally, to extend this solution to a full algorithm which protects all sketches, the authors observe computing $f(\bz' + \bq)$ is a task of the same form as the original problem: let $\bq = \bq_1 + \bq_2$, where $\bq_1$ is the prefix and $\bq_2$ is the evolving suffix. Then, to estimate $f(\bz' + \bq)$, one can use the estimator $f(\bz' + \bq_1 - \bu) + f(\bu + \bq_2)$, where $\bq = \bq_1 + \bq_2$ and $\bu$ is the iterate at the next level of the recursion. By expanding the recursion into a full $B$-ary tree over the entire stream, they guarantee that the algorithm only needs to maintain a \textit{single} active sketch in each level, and each sketch only needs to tolerate $\O{B \cdot \log m}$ adaptive interactions throughout the stream.

\paragraph{Techniques for privacy.}
A crucial property of the above approach is that each sketch $\bA$ is used to output a new estimate only $\O{B \cdot \log m}$ times, enabling us to argue that the sketch in each block can be ``robustified'' with only a small overhead in the total space. This property of their algorithm -- which limits the number of fresh re-computations performed by each sketch -- is precisely what we exploit to obtain private algorithms for the same class of functions. 

As above, let us focus on the case that $\bA$ is used to sketch $\bz - \bz'$ and $\bB$ is used for $\bz' + \bq$, and suppose we only need to protect $\bA$. Following the analysis of the insertion-only warm up, we must ensure that (1) each comparison of the estimator to the corrector's value is implemented privately, and (2) each update $u_t$ participates in a bounded number of fresh released-estimates, each of which is differentially private. To privatize released estimates, we simply replace sketches $\bA$ and $\bB$ with single-release DP sketches $\tilde \bA$ and $\tilde \bB$ using the framework of \cite{BlockiGMZ23}; then, each such sketch satisfies $\left(\eps, \delta\right)$-DP and computes an estimate to $f(\bx)$ up to $(1+\rho)$ multiplicative error and $\polylog(n)$ additive error. Now, it suffices to privatize the comparisons of $\tilde \bA(\bz - \bz') + \tilde \bB(\bz' + \bq)$ to the corrector's value $\tilde \bA(\bz + \bq)$. To this end, we observe that the key property of the robust algorithm is that the estimator can only become inaccurate at most $\O{\log m}$ times \footnote{We remark that in \cite{GribelyukLWYZ26a}, this was shown for the standard streaming setting where the algorithm only has multiplicative error. As we show in \Cref{lem:bounded:iterations:triangle}, this bound still holds when the algorithm incurs additive error as well.}, so the number of times that $\bz'$ is updated and a fresh estimate is released is only $\O{\log m}$. In other words, the \emph{target} $\{\calE > 0\}$ for \[\calE = \tilde \bA (\bz- \bz') + \tilde \bB(\bz' + \bq) - \kappa \cdot \tilde \bA(\bz + \bq) - \beta\] is hit only $\O{\log m}$ times. By choosing $\eps, \delta$ appropriately, this allows us to obtain $(\eps, \delta)$-DP for the entire transcript of private comparisons and releases while incurring only $\polylog(n)$ additive error.


\paragraph{Error guarantees.}
Finally, for the complete algorithm, we follow the structure of \cite{GribelyukLWYZ26a} and maintain a $B$-ary tree of height $H$ over the stream, where each block $\calP_i$ maintains an independent linear sketch $\bA_i$ and only a single sketch is active in each level. At the bottom level $i = 1$, each block receives $\O{\log m}$ stream updates. We then implement the privatized estimator-corrector-learner framework at each level $i$ of the recursive tree. A new block in level $i$ is formed either when the iterate in the parent level $i+1$ changes, or $B$ child blocks have passed. Importantly, we emphasize that the estimate $\tilde P_i$ for $f(\bz- \bz')$ \textit{re-uses} the previously-released value as long as the input $\bz - \bz'$ is fixed; a new estimate is only re-computed when the iterate $\bz'$ in the parent node changes and a new recursion starts, or when the iterate in level $i$ changes.

As a result of this hierarchical structure, it immediately follows that for any fixed update $u_t$, at most $B \cdot H$ sketches will directly sketch $u_t$\footnote{Note that $\bz' \gets -\bq$ will carry information about updates in $\bq$ into other blocks of the tree. However, these updates are always shifted into earlier sibling nodes, of which there are at most $B$, so the total number of times that updates in $\bq$ are exposed is at most $L \cdot B \cdot H$.}. An inherent complication in the algorithm of \cite{GribelyukLWYZ26a}, which we have not yet discussed, is that in order to guarantee that $f(\bz- \bz')$ decreases each time that $\bz' \gets -\bq$ is updated, they must set the allowable multiplicative error $\kappa$ to be progressively larger in each level of the tree. For our algorithm, this means that the overall algorithm incurs multiplicative error $\kappa^H$. Notably, as long as $H = o(\log n)$, the algorithm will have sub-polynomial multiplicative error. Also, as the estimator is compared against corrector $\tilde \bA(\bz + \bq)$ in each of the $B$ child blocks, the sketch $\tilde \bA(\bz + \bq)$ actually be private for $\O{B \cdot \log m}$ releases. In particular, this means that for a stream of length $m = \poly (n) $, we must have $B^H \geq m$, so by setting the branching factor $B = n^{o(1)}$ and height $H = \omega(1)$, our algorithm achieves  multiplicative error $\kappa^H = \omega(1)$ and the additive error $n^{o(1)}$. Concretely, if $H = \log \log m$ and $B = m^{1/\log \log m}$, the algorithm has $O(\log m)$ multiplicative error and $\tO{m^{1/\log \log m}}$ additive error; on the other hand, setting $H = \sqrt{\log m}$ and $B = 2^{\sqrt{\log m}}$ yields multiplicative and additive errors which are $\tO{2^{\sqrt{\log m}}}$.

\section{Preliminaries}
We first recall the definitions for approximate event-level differential privacy, as well as several standard facts.

\begin{definition}[Neighboring streams]
    Let $\pi, \pi'$ be two streams of length $m$, where each update is defined as $u_t = (a_t, \Delta_t)$ for $a_t \in [n]$ and $\Delta_t \in \{1, -1\}$. The streams $\pi$ and $\pi'$ are event-level neighbors ($\pi \sim \pi'$) if $\pi'$ can be obtained from $\pi$ by replacing a single stream update with $\bot$. 
\end{definition}

\begin{definition}[Approximate Differential Privacy]

An algorithm $\calA$ is called $(\eps,\delta)$ differentially private if for any pair of neighboring inputs $\pi \sim \pi'$, for all events $S$ in the output image of $\calA$, 

\[\Pr[\calA(\pi) \in S] \leq e^{\eps} \cdot \Pr[\calA(\pi') \in S] + \delta.\]

If $\delta = 0$, we say that $\calA$ is $\eps$-DP (pure differential privacy).
\end{definition}

\begin{lemma}[Post-processing]\label{lem:dp:postprocessing}
    If $\calA$ is $(\eps, \delta)$-differentially private with respect to $\pi$ and $f$ is any randomized function, then $(f\circ \calA)$ is also $(\eps,\delta)$-differentially private with respect to $\pi$.
\end{lemma}

\paragraph{Adaptive DP under Continual Release.}

Our algorithms satisfy the stronger notion of \textit{adaptive} differential privacy under continual observation, which was first introduced in \cite{JainRSS2023}. Specifically, at each time step $t \in [m]$, the computationally-unbounded adversary observes the output $Z_t$ of the algorithm, and may choose the next update $u_{t+1}$ depending on all previous outputs $\{Z_1, \ldots, Z_t\}$ and previous stream updates $\{u_1, \ldots , u_t\}$. The adaptive continual release setting can be viewed as a two-player game between the algorithm $\calA$ and the privacy adversary \textit{Adv}:

\begin{enumerate}
    \item At each time $t \in [m]$ except for $t = t^*$, \textit{Adv} selects an update $u_t$ which is directly sent to the algorithm $\calA$. The algorithm returns an estimate $Z_t$, which is recorded by \textit{Adv}.
    \item At time  $t = t^*$, \textit{Adv} provides two records $u_{t^*}^{(0)}$ and $u_{t^*}^{(1)}$. This creates two \textit{versions} of the game corresponding to the algorithm receiving input $u_{t^*}^{(b)}$ for $b \in \{0,1\}$ at time $t^*$.
\end{enumerate}

Then, the mechanism $\calA$ is event-level differentially private if the distributions of outputs, in the adversary's view, are close in the two versions of the game. This is formalized in the definition below.

\begin{definition}[Adaptive Event-Level DP under Continual Observation]\label{def:adaptive:cont:release}
A mechanism $\calA$ is $(\eps,\delta)$ event-level DP in the adaptive continual release model if for any adversary \textit{Adv}, 
\[V_{\calA, \textit{Adv}}^{(0)} \simeq_{\eps, \delta} V_{\calA, \textit{Adv}}^{(1)}\]

where  $V_{\calA, \textit{Adv}}^{(b)}$ denotes the \textit{view} of the adversary at the end of the game with challenge update $u_{t^*}^{(b)}$ for $b \in \{0,1\}$. The view consists of the internal randomness of \textit{Adv} and the entire transcript of updates $\{u_t\}_{t \in [m]}$ and algorithm responses $\{Z_t\}_{t \in [m]}$.
\end{definition}

\paragraph{Target Charging Technique.}

Finally, we recall the target charging technique, which was developed in the work of \cite{CohenLyu23}. Informally, the setting is as follows: suppose the output of a differentially private algorithm is checked against some \textit{target} $m$ times, and each check results in $\top$ or $\bot$, indicating that the target was hit or not. Suppose the maximum number of times that the check could return $\top$ is $K$. In this case, the target charging technique allows us to argue that the total privacy cost scales with $K$ rather than the total number of comparisons $m$. This is especially useful if $K = o(m)$, which will indeed be the setting in our algorithm. We begin by defining a $q$-target.

\begin{definition}[$q$-target for $(\eps, \delta)$-DP]
    Let $\calA: X^n \rightarrow \calY$ be a randomized algorithm. For $q \in (0,1]$ and $\eps > 0$, a subset $\top \subseteq \calY$ of all possible outcomes is a $q$-target of $\calA$ if the following holds: For any pair $\bD^0$ and $\bD^1$ of neighboring data sets, there exist $p \in [0,1]$, and five distributions $\bC$, $\bB^b$, and $\bE^b$ (for $b \in \{0,1\}$) such that $\bD^0$ and $\bD^1$ can be written as mixtures:
    \[\bD^0 \equiv (1-\delta) \cdot (p \cdot \bC + (1-p) \cdot \bB^0) + \delta \cdot \bE^0\]
    \[\bD^1 \equiv (1-\delta) \cdot (p \cdot \bC + (1-p) \cdot \bB^1) + \delta \cdot \bE^1\]

    such that $\bB^0 \approx_\eps \bB^1$ and $\min\left(\Pr[\bB^0 \in \top], \Pr[\bB^1 \in \top] \right) \geq q$.
\end{definition}

A \NotPrior target can be defined as any set of outcomes except for a particular set, called $\bot$.

\begin{lemma}[\NotPrior target \cite{CohenLyu23}]\label{lem:notprior:target}
    Let $\calA: X \rightarrow \calY \cup \{\bot\}$, where $\bot \not \in \calY$, be an $(\eps, \delta)$-DP algorithm. Then the set of outcomes $\calY$ constitutes an $\frac{1}{e^{\eps} + 1}$-target for $\calA$.
\end{lemma}

Next, we recall the \ConditionalRelease mechanism, which exactly represents the private comparisons which are implemented in our algorithm. Specifically, define $\calA_{\top}$ to be a mechanism which receives a dataset $D$ and computes $y \gets \calA(D)$. If $y \in \top$ (i.e. $y$ satisfies the target condition), then the mechanism releases $y$, and otherwise publishes $\bot$. By analyzing the \ConditionalRelease mechanism through the lens of repeated mechanism calls with the \NotPrior target $\top$, \cite{CohenLyu23} show the following: 

\begin{lemma}[\ConditionalRelease \cite{CohenLyu23}]\label{lem:cond:release}
    $\calA_{\top}$ satisfies the privacy parameters of $\calA$ and $\top$ is a \NotPrior target of $\calA_{\top}$.
\end{lemma}

Finally, as our algorithm runs in the adaptive setting, we verify that the standard target-charging framework can be extended to the adaptive (dynamic) setting where the private dataset is updated over time.

\begin{lemma}[Adaptive target charging]\label{lem:adaptive:target}
Let $\eps_0 \in (0,1)$, $q \in (0,1]$, $\tau_{\textrm{rel}}, \tau_{\top} \in \mathbb{N}$, and $\tau_{\delta} \geq 0$. Suppose the following conditions hold:

\begin{enumerate}
    \item Each instance $\calA_c$ is $(\eps_0, \delta_c)$-DP with respect to event-level streams.
    \item Each non-release target $\top_c$ is a $q$-target with $(\eps_0, \delta_c)$ for $\calA_c$.
    \item For every time $t$ and every transcript, the mechanism guarantees:
    \begin{itemize}
        \item At most $\tau_{\textrm{rel}}$ release calls involve the update at time step $t$.
        \item At most $\tau_{\top}$ non-release calls involve $t$ when producing an output.
        \item $\delta_{\textrm{rel}} + \delta_{\textrm{test}} = \sum_{c: t\in c} \delta_c \leq \tau_{\delta}$.
    \end{itemize}
\end{enumerate}

Let $r:= \tau_{\textrm{rel}} + (1+\zeta)\tau_{\top}/q$ and $\delta^* := \exp\left(-\zeta^2 \tau_{\top}/(2(1+\zeta)\right)$. For every $\zeta >0$ and $\delta \in (0,1)$, the mechanism is event-level $(\eps', \delta')$-DP under adaptive continual observation with 

\[(\eps', \delta') = (r \eps_0, \tau_{\delta} + \delta^*)\]
 
\end{lemma}
\begin{proof}
    First, observe that by averaging over all possible choices of the adversary's randomness, it suffices to prove the claim for a deterministic adversary. To show   privacy in the adaptive continual release model, we proceed via a simulation-based argument, as in \cite{JainRSS23}. Let $u_1, ..., u_m$ be the sequence of inputs to the algorithm, and let $u_{t^*}^{(b)}$ denote the input at the challenge time-step $t = t^*$ for $b \in \{0,1\}$, as in \Cref{def:adaptive:cont:release}. 
    
    Let $\calS$ be the simulator, who knows both challenge values and can run the adversary by itself. On the other hand, the ``data holder'' $\calH$ knows the realization $b$. Importantly, note that before the challenge time $t^*$, both versions of the stream are the same, and after time-step $t^*$, each update is a deterministic function of the adversary's (fixed) randomness and the published transcript up to that time. Let $I_c$ denote the set of updates that the output $\calA_c$ depends on. Then, for any call $c$ where $t^* \not \in I_c$, $\calS$ can simulate the call. Alternatively, in the case that the challenge time-step $t^* \in I_c$, the simulator will need to reference the data holder $\calH$. Recall that the two inputs are event-level neighbors by assumption. Analyzing the privacy cost of the simulator's calls to $\calH$ can exactly be accounted for by applying basic composition: under the assumption that the target is hit at most $\tau_{\textrm{rel}}$ times for ``release'' calls, this component of the mechanism is $(\tau_{\textrm{rel}}\cdot \eps_0, \delta_{\textrm{rel}})$-DP.

    At this point, it suffices to bound the privacy loss due to the non-release calls (i.e. simulator calls to $\calH$ to check whether target $\top_c$ is hit). In fact, the privacy loss due to such calls can be bounded by exactly applying the target-charging argument of \cite{CohenLyu23}. Note that a simulation failure occurs with probability $\delta_c$, so by composition the total failure probability is $\delta_{rel} + \delta_{test} = \sum_{c: t \in c} \delta_c \leq \tau_{\delta}$. Also, if $\calH$ receives more than $(1+\zeta)\tau_{\top}/q$ calls for some $\zeta \in (0,1)$, then $\calS$ designates failure; by assumption, the total number of calls to $\calH$ is at most $\tau_{\textrm{rel}}$. The rest of the argument is the same as in \cite{CohenLyu23} and implies that the total number of calls to $\calH$ is at most $\frac{(1+\zeta)\tau_{\top}}{q}$, except with probability $\delta^* := \exp\left(-\zeta^2 \tau_{\top}/(2(1+\zeta)\right)$. 
\end{proof}
\paragraph{Single-release DP streaming algorithms.} We now recall the result of \cite{BlockiGMZ23}, which provides a general framework to convert any $(\alpha, \beta, \delta)$-approximation algorithm with bounded global sensitivity into an $(\eps, \delta')$-differentially private algorithm, where $\delta' \approx \delta (1+\eps)$. Importantly, note that the following results hold only for a \textit{single} release at the end of the stream.

\begin{theorem}[\cite{BlockiGMZ23}]\label{thm:approximation:alg:private}
    Suppose $\calA_f$ is an $(\rho, \beta, \delta)$-approximation of $f: \calD \rightarrow \mathbb{R}$. Then, for all $\eps > 0$, $\delta = \delta(n) > 0$, $\rho \geq 0$ and $\beta \geq 0$, there is an algorithm $\calA_f'$ such that 

    \begin{enumerate}
        \item \textbf{Privacy:} $\calA_f'$ is $(\eps, \delta')$-differentially private for $\delta' = \delta(1+\exp(\eps/2))$.
        \item \textbf{Accuracy:}
        For all $D \in \calD$ and $\gamma > 0$, with probability $1- \delta - \exp(-\gamma)$, 
        \begin{align*}
           \calA_f' \geq  (1-\rho') f(D) - \beta' - \frac{2\Delta_f}{\eps} \cdot \gamma
        \end{align*} and 
        \begin{align*}
            \calA_f' \leq (1+\rho') f(D) + \beta' + \frac{2\Delta_f}{\eps} \cdot \gamma
        \end{align*}

        where $\rho' = \frac{\rho(\eps + 16 \gamma)}{12\log(4/\delta)}$, $\beta' = \beta\left(\frac{2\gamma \rho}{3 \log(4/\delta)} + \frac{8\gamma}{\eps} + 1 \right)$, and $\Delta_f := \max_{D, D', D\sim D'} \|f(D) - f(D') \|_1$. 
        \item \textbf{Computational Resources:} $\calA_f'$ uses $R\left(n, \frac{\eps \rho}{\log(4/\delta)}, \beta, \delta \right)$ resource, where $R(\cdot, \cdot, \cdot)$ is the amount of a computational resource used by $\calA_f$.
    \end{enumerate}
\end{theorem}

In fact, the algorithm $\calA'_f$ which attains the guarantees in \Cref{thm:approximation:alg:private} is very simple: it suffices to add Laplace noise with appropriate parameters, as shown in \Cref{alg:approximation:private} below. 

\begin{algorithm}[!htb] \label{alg:approximation:private}
\caption{$(\eps, \delta)$-differentially private framework $\calA_f'$ for tunable approximation algorithm $\calA_f$}
\label{alg:approximation:private}
\begin{algorithmic}[1]
\State{Let $X$ be the input dataset, let $\rho \in (0,1)$ and $\eps >0$, $\delta >0$ be DP parameters.}
\State{Let $\calE := \calA_f(X, \rho', \tau, \delta/2)$ where $\rho' := \frac{\eps \rho}{12 \log(4/\delta)}$.} \\
\Return{$\calE + \textrm{Lap}\left( \frac{2(4 \rho' \calE + 4\tau + \Delta_f)}{\eps}\right)$}
\end{algorithmic}
\end{algorithm}

As a direct corollary of \Cref{alg:approximation:private}, one can obtain single-release $(\eps, \delta)$-DP streaming algorithms for a variety of problems, such as all $L_p$ norms for $p \geq 1$ and $F_p$ moments for $p < 1$, and Bernstein functions. As we will crucially rely on these one-shot algorithms in our framework, the precise statements of the resulting algorithms and their guarantees are presented below. To start, we recall important preliminaries regarding streaming algorithms for $F_p$ moment estimation for all $p \geq 0$. Note that any streaming algorithm for $F_p$ moment estimation can be used to estimate the $L_p$ norm by running the $F_p$ algorithm with accuracy $\eps^p$  and taking the $p$-th root of the estimate; this only affects the space by $\poly(1/\eps)$.

\begin{theorem}[\cite{Indyk06,Li08,KaneNW10a,KaneNW10b,KaneNPW11}]
\label{thm:obliv:small:fp}
Given $p\in[0,2]$ and  accuracy $\rho\in(0,1)$, there exists a linear sketching turnstile streaming algorithm that uses $\O{\frac{1}{\rho^2}\log^2 n \log \frac{1}{\delta}}$ bits of space on a universe of size $n$ and a stream of length $m=\poly(n)$ and with probability $1-\delta$, outputs a $(1+\rho)$-approximation to the $F_p$ moment. 
\end{theorem}

\begin{theorem}[\cite{Ganguly11,Ganguly12,GangulyW18}]
\label{thm:lp:est:big}
Given $p>2$, $\delta\in(0,1)$, and an insertion-deletion stream that defines a frequency vector $\bx\in\mathbb{R}^n$, there exists a one-pass algorithm that, with probability at least $1-\delta$, outputs a $(1+\rho)$-multiplicative approximation to $\|\bx\|_p^p$. 
The algorithm is a linear sketch and uses $\tO{\frac{1}{\rho^2}n^{1-2/p}\log\frac{1}{\delta}}$ bits of space. 
\end{theorem}

We now bound the sensitivity of $L_p$ norms for $p \geq 1$ and $F_p$ moments for $p \in [0,1]$.
\begin{lemma}[Sensitivity of $L_p$ norms]\label{lem:sensitivity:Lp}
    For $p \geq 1$, the global sensitivity of the $L_p$ norm is at most $1$.
\end{lemma}
\begin{proof}
   Let $\bx, \by \in \mathbb{R}^n$ be two neighboring frequency vectors, such that $\|\bx - \by\|_1 \leq 1$. Then, we have that $\|\bx - \by\|_p \leq \|\bx - \by\|_1 \leq 1$, as claimed.
\end{proof}

\begin{lemma}[Sensitivity of $F_p$ moments]\label{lem:sensitivity:Fp}
   For $p \in [0,1]$, the global sensitivity of the $F_p$ moment is bounded by 1. 
\end{lemma}
\begin{proof}
    Let $\bx, \by \in \mathbb{R}^n$ satisfy $\|\bx - \by\|_1 = 1$. Now, observe that $\left ||x_i|^p - |x_i - 1|^p \right | \leq 1$ for any $i \in [n]$, so it follows that $\|\bx - \by\|_p^p \leq 1$. Similarly, we have that $\|\bx - \by\|_0 \leq 1$ as the vectors differ in one coordinate.
\end{proof}
By combining \Cref{lem:sensitivity:Lp} with \Cref{thm:obliv:small:fp} and \Cref{thm:lp:est:big}, and boosting the failure probability to be any $\eta > 0$ by running $k =\log(1/\eta)$ instances of the algorithm in parallel and taking the median over all outputs, we obtain the following corollaries. We allocate privacy parameters $\varepsilon/k$ and $\delta/k$ to each copy, so that the resulting mechanism is $(\varepsilon,\delta)$-differentially private by basic composition. In applications of these results, we state the corollaries in terms of multiplicative error $(1+\rho)$ rather than $(1+\rho')$, for notational convenience.

\begin{corollary}[$L_p$ norms for $p \geq 1$]
For all $\eps > 0, \delta > 0$, $\rho \in (0,1)$, $\beta \geq 0$, there is an algorithm $\calA$ which, given a frequency vector $\bx \in \mathbb{R}^n$, maintains a linear sketch and satisfies the following properties:

\begin{enumerate}
    \item \textbf{Privacy:} $\calA$ is $(\eps, \delta')$-DP for $\delta' = (1+\exp(\eps/2)) \cdot \delta$.
    \item \textbf{Accuracy:} For any frequency vector $\bx \in \mathbb{R}^n$ with entries bounded by $\poly(n)$, with probability $1-\eta$,

        \begin{align*}
            (1-\rho')\cdot \|\bx\|_p  - \frac{2\log \left( \frac{\log(1/\eta)}{\delta}\right)\log \left(\frac{1}{\eta}\right) }{\eps} \leq \calA(\bx) \leq (1+\rho') \cdot \|\bx\|_p + \frac{2 \log \left(\frac{\log(1/\eta)}{\delta}\right)\log \left(\frac{1}{\eta}\right) }{\eps} 
        \end{align*}

        where $\rho' = \frac{\rho\left(\eps + 16 \log\left(\frac{\log(1/\eta)}{\delta} \right)\right)}{12 \log(4 \log(1/\eta)/\delta)}$. In particular, we can set $\rho' = 2 \rho$.

    \item \textbf{Space:} For $p \geq 2$, the $L_p$ norm estimation algorithm uses $\tO{\frac{1}{\eps^2 \rho^2} n^{1-2/p} \log^3\left( \frac{\log(1/\eta)}{\delta}\right)\log^3(1/\eta)}$ space. For $p \in [1, 2]$, the algorithm uses $\tO{\frac{1}{\eps^2 \cdot \rho^2} \log^2 n \log^3 \left(\frac{\log(1/\eta)}{\delta}\right) \log^3(1/\eta)}$ bits of space.
\end{enumerate}
\end{corollary}

\begin{corollary}[$F_p$ moments for $p \leq 1$]
    For all $\eps > 0$, $\rho \in (0,1)$, $\beta \geq 0$, there is an algorithm $\calA$ which, given a frequency vector $\bx \in \mathbb{R}^n$, maintains a linear sketch and satisfies the following properties:

    \begin{enumerate}
        \item \textbf{Privacy:} $\calA$ is $(\eps, \delta')$-DP for $\delta' = (1+\exp(\eps/2)) \cdot \delta$.
        \item \textbf{Accuracy:} For any frequency vector $\bx \in \mathbb{R}^n$ with entries bounded by $\poly(n)$, with probability $1-\eta$,

        \begin{align*}
            (1-\rho')\cdot \|\bx\|_p^p  - \frac{2\log \left( \frac{\log(1/\eta)}{\delta}\right) \log \left(\frac{1}{\eta}\right)}{\eps} \leq \calA(\bx) \leq (1+\rho') \cdot \|\bx\|_p^p + \frac{2 \log \left(\frac{\log(1/\eta)}{\delta}\right)\log \left(\frac{1}{\eta}\right) }{\eps} 
        \end{align*}

        where $\rho' = \frac{\rho(\eps + 16 \log\left(\frac{\log(1/\eta)}{\delta} \right))}{12 \log(4\log(1/\eta)/\delta)}$. In particular, we can set $\rho' = 2 \rho$.

        \item \textbf{Space:} The $F_p$ estimation algorithm uses $\tO{\frac{1}{\eps^2 \rho^2} \log^2 n \log^3 \left(\frac{\log(1/\eta)}{\delta}\right)\log^3(1/\eta)}$ bits of space.
    \end{enumerate}
\end{corollary}

\section{Private Insertion-Only Streaming under Adaptivity}

In this section, we show a simple but general framework to design event-level private streaming algorithms in the insertion-only setting under adaptive updates.\footnote{In a recent independent and concurrent work, \cite{GogateTZ26} gave an equivalent private continual release algorithm based on sketch-switching for any monotone statistic in the insertion-only streaming setting.} We describe the algorithm here as a warm-up for our algorithm in the turnstile streaming setting, which is significantly more involved but uses similar ideas. The core idea is to minimize the total number of re-computations performed throughout the stream by applying the \textit{sketch-switching} technique of \cite{Ben-EliezerJWY22}.

\begin{figure}[!htb]
\begin{mdframed}
\begin{enumerate}
    \item Initialize $\lambda$ independent instances $\calA_1,..., \calA_\lambda$ of an $(\eps/\lambda, \delta/(2m\lambda))$-DP sketching algorithm for $f$, where $\lambda = \lceil \log_{1+\rho} m \rceil$. Each $\calA_i$ is obtained by applying \Cref{thm:approximation:alg:private} to a standard non-private sketching algorithm for $f$, and returns a $(1+\rho/2, \beta)$-approximation to $f(\bx)$ for any input $\bx \in \mathbb{R}^n$.
    \item Initialize a counter $c = 1$ and let $v = 0$.
    
    \item For each stream update $u_t$ for $t \in [m]$, feed $u_t$ to all copies of the algorithm $\calA_1,..., \calA_{\lambda}$. To release an estimate, execute the following private comparison: if $c \leq \lambda$, 
    \begin{itemize}
        \item If $v - (1+\rho/2) \cdot \calA_{c+1} - \beta < 0$ and $v - (1-\rho/2) \cdot \calA_{c+1} + \beta > 0$,  return $v$.
        \item Otherwise, set $v \gets \calA_{c+1}(\bx^{(t)})$, $c \gets c +1$, and return the new value $v$.
    \end{itemize}
\end{enumerate}
\end{mdframed}
\caption{Sketch-switching algorithm for private and robust insertion-only streaming.}\label{fig:insert:only:private}
\end{figure}

For any sketchable function $f:\mathbb{R}^n \rightarrow \mathbb{R}$ which is monotonically increasing under insertions and admits a non-private streaming algorithm, we can obtain an $(\eps,\delta)$-DP continual release algorithm for $f$, as shown in \namedref{Figure}{fig:insert:only:private}. As this algorithm simply applies sketch-switching to a collection of private sketches $\calA_1,..., \calA_{\lambda}$, it is immediate that this algorithm is adversarially robust by \cite{Ben-EliezerJWY22} and uses total space $\O{\lambda \cdot \textrm{Space}(\calA_1)}$ throughout the stream. In the following, we will show that this algorithm is also $(\eps, \delta)$-DP in the continual release setting. To this end, let $\calT_t$ denote the transcript of symbols $\{\bot, \top\}^*$ such that $\bot$ denotes that the private comparison returns YES and $\top$ denotes NO. Suppose $\top$ is returned at most $K$ times throughout the stream. Then, by applying the \textit{target charging technique}, we will show that the total privacy cost scales with $K$ rather than the total number of comparisons.

\begin{proposition}[Adaptively Robust and Private Algorithm, Insertion-only]
Let $f$ be any monotonically increasing function under insertions which satisfies $f(\mathbf{0}) = 0$, has sensitivity $\Delta_f$, and admits a linear sketch in the classical streaming model. Let $\rho \in (0,1)$ be an accuracy parameter, and let $\lambda = \O{\log_{1+\rho}(m)}$. Then, the algorithm which performs sketch switching on $\lambda$ private sketches (as in \namedref{Figure}{fig:insert:only:private}) satisfies the following:

\begin{enumerate}
    \item \textbf{Privacy:} The algorithm is $(\eps, \delta)$-DP under adaptive continual observation, with a per-release privacy budget of $\eps_0 = \O{\eps/\lambda}$, $\delta_0= \delta/(2\lambda \cdot m)$.
    \item \textbf{Accuracy:} With probability $1-\eta$, the algorithm returns an estimate for $f$ up to $(1+\O\rho)$ multiplicative error and $\beta$ additive error, for $\beta = \O{ \frac{\Delta_f \cdot \lambda \log(m/\eta) \log(m \cdot \lambda/\delta)}{\eps}}$ at all times. 
\end{enumerate}

For streams of length $m = \poly(n)$, the algorithm uses $\O{\lambda \cdot S(\rho', n)}$ bits of space for $\rho' = \frac{\eps_0 \rho}{\log(\frac{\log(1/\eta)}{\delta_0}) \cdot \log(1/\eta)}$, where $S$ denotes the non-robust space complexity of $f$.
\end{proposition}
\begin{proof}

We first argue the privacy guarantees of the sketch switching-based algorithm. 
\paragraph{Privacy.} We proceed by separately tracking the privacy losses due to two components of the algorithm: (1) first, we consider the private comparisons performed at each time step to decide whether the current $v$ is accurate, and (2) we track the privacy loss of releasing $\lambda$ new  estimates of the algorithm. First, observe that each comparison $v \in (1\pm \rho/2) \cdot \calA_{c+1}$ is $(2\eps_0, 2\delta_0)$-DP, so each check has an associated \NotPrior target $\top = \mathbf{1} \left(v - (1+\rho/2)\calA_{c+1} - \beta > 0 \lor v - (1-\rho/2)\calA_{c+1} + \beta < 0\right)$ with $q = \frac{1}{e^{2\eps_0} + 1}$. By construction, with high probability there are at most $\lambda$ checks which hit the target $\top$, and moreover the algorithm terminates after $\lambda$ target-hits.

At this point, observe that any update at time $t_0$ will participate in all future target hits and releases, of which there are at most $\lambda$. Since each independent instance $\calA_i$ is $(\eps_0, \delta_0)$-DP, we apply the TCT analysis to the \ConditionalRelease mechanism of \cite{CohenLyu23}, taking into account the dynamically changing dataset and adaptive updates:  by \Cref{lem:adaptive:target} we conclude that the algorithm's outputs satisfy $(r \cdot \eps_0, \delta')$-DP, where $r = \lambda + (1+\zeta)\lambda/q = \O{\lambda}$ and \[\delta' = \lambda \cdot \delta_0 + \sum_{\textrm{involving call } c }\delta_0 + \delta_{\textrm{TC}} \leq \delta \]

 where $\delta_{\textrm{TC}} = \exp\left(-\zeta^2 \lambda/2(1+\zeta) \right)$ is the target-charging failure probability by \Cref{lem:adaptive:target}. 

\paragraph{Robustness and Space.} Adversarial robustness follows directly from the sketch-switching analysis of \cite{Ben-EliezerJWY22}. Since the algorithm maintains $\lambda$ copies of a single-release private algorithm $\calA_i$ with accuracy $\rho'$, the total space bound follows from \Cref{thm:approximation:alg:private} as well.

\end{proof}

\section{Private Turnstile Streaming Algorithms under Adaptive Updates}

In this section, we extend the privatization described above to the turnstile setting, where updates may be defined as insertions or deletions of elements of the universe. The structure of our algorithm is inspired by the recent robust framework of \cite{GribelyukLWYZ26a}, which gave the first sublinear-space algorithms for a variety of problems in the adaptive setting. Our algorithm achieves $\O{\log n}$ multiplicative error and $\tO{n^{1/\log \log n}}$ additive error \footnote{More generally, our algorithm can be viewed as maintaining a recursive $B$-ary tree of height $H$ over the stream of length $m = \poly(n)$. The branching factor $B$ and height $H$ can be chosen to give an $\tO{\kappa^H}$ multiplicative error and $\tO{\kappa^H \cdot B L  H}$ additive error, under the condition that $B^H \geq m$, $B \geq L$, and $L = \O{\log m}$.}, and applies to any symmetric function $f: \mathbb{Z}^n \rightarrow \mathbb{R}$ which satisfies an approximate triangle inequality
\[f(\bx-\bz) \leq \gamma \left(f(\bx-\by) + f(\by-\bz)\right), \textrm{ for all } \bx, \by, \bz \in \mathbb{R}^n \]

for some fixed $\gamma >0$, $f(\mathbf{0}) = 0$, and admits a linear sketch with $(1+\alpha)$ multiplicative error for $\alpha \in (0,1)$. Let $\Delta_f$ denote the global sensitivity of $f$.

\paragraph{Algorithm Description.}
The algorithm maintains a tree structure with branching factor $B$ and height $H$ over the stream of length $m = \poly(n)$. In particular, each block $C_{i,j}$ (level $i$, block $j$) maintains an independent linear sketch $\bA_{i,j}$ which is initialized at the beginning of this block. At the bottom level, each sketch is only responsible for $\O{\log m}$
adaptive stream updates. Importantly, we emphasize that each node in level $i$ is formed either when $B$ blocks in level $i-1$ have passed, or when the iterate in the parent node (level $i+1$) changes. Moreover, an estimate $\tilde P_i$ is \textit{re-used} as long as the input to level $i$ is fixed: namely, $\tilde P_i$ is only re-computed when the iterate of the parent-node changes (which starts a new recursion) or $\bz'$ changes.

Let $\calP_i$ be the current active block in level $i$. Then, $\EstLevel(i, \bA_i \bz)$ implements the estimator-corrector-learner framework: at each time $t$, the algorithm computes $\tilde P_i$ using the single-release DP sketch in \Cref{thm:approximation:alg:private}, and the private estimate $\tilde Q_i$ is computed recursively. Before releasing an estimate, the algorithm first calls \PrivateCheck to test whether the private estimator $\tilde P_i + \tilde Q_i$ is close to the corrector's private estimate $\calA_i$. If $\tilde P_i + \tilde Q_i$ is accurate, then the algorithm simply returns $\tilde P_i + \tilde Q_i$; otherwise, it updates the current iterate $\bz' \gets -\bq$ and returns the private estimate produced by $\calA_i$. Observe that at the bottom level $i = 1$, we simply pay for $\O{\log m}$ private releases using basic composition.

\begin{algorithm}[!htb]
\caption{$\EstLevel(i,\bA_i\bz)$ for event-level DP estimation of $f(\bx)$}
\label{alg:est:level:general:triangle:intro}
\begin{algorithmic}[1]
\State{Let $\calP_i$ be the active block at level $i$}
\State{Let $\bA_i$ be the non-private $(1+\rho)$-approximation sketch for $\calP_i$ for $\rho = 0.1$.}
\State{Let $\tilde \bA_i$ be the sketch for $\calP_i$ via \Cref{thm:approximation:alg:private} with global sensitivity $\Delta_f$. }\State{}\Comment{$\left(1+\rho, \beta \right)$-approximation for $f$, $(\eps_1, \delta_1)$-DP, robust for $\O{B\log m}$ adaptive updates.}
\State{Let $\eps_1 = \frac{\eps}{100 L \cdot B \cdot H}$, $\delta_1 = \frac{\delta}{10 m H \cdot B \cdot L \cdot (1+\exp(\eps/2))}$, $\rho' := \frac{\eps_1 \rho}{12 \log (4/\delta_1)}$.}
\State{Let $\beta = \frac{2i \cdot \kappa^i \cdot\Delta_f \log(\log(1/\eta)/\delta) \log(1/\eta)}{\eps_1}$ be the additive error of level $i$.}
\State{}
\State{Let $\calA_i$ be a $(1+\rho, \beta)$-approximation to $f(\bz + \bq)$, } \Comment{$(\eps_1, \delta_1)$-DP and robust for $\O{B\log m} $ adaptive updates.}
\If{$i\neq 1$}
\State{Let $\bq = \bq_0 + \bq_1$}
\State{$\tilde P_i\gets \tilde \bA_i(\bz + \bq_0 - \bz')$}\Comment{For fixed $\bz'$, re-use cached estimate for $f(\bz -\bz')$.}

\State{$\tilde Q_i\gets\EstLevel(i-1,\tilde \bA_{i-1}(\bz'+\bq_1))$} 
\Else
\State{$\tilde P_i\gets 0$}
\State{Let $\bq_1$ be the active part of the query in $\calP_i$}
\State{$\tilde Q_i\gets \tilde \bA_1(\bz'+\bq_0+\bq_1)$}
\EndIf

\If{$\PrivateCheck(i, \bA_i \bz)$ returns $\bot$} 
\State{\Return $\tilde P_i + \tilde Q_i$}
\Else
\State{$\bz' \gets -\bq$} 
\State{\Return $\calA_i$.}
\EndIf
\end{algorithmic}
\end{algorithm}

\begin{algorithm}[!htb]
\caption{$\PrivateCheck(i,\bA_i\bz)$ for event-level DP estimation of $f(\bx)$}
\label{alg:est:level:privatecheck}

\begin{algorithmic}[1]
\State{Let $\calA_i$ be the private corrector sketch for $f$.}
\State{Let $\calP_i$ be the active block in level $i$, $L_i = \O{\log m}$.}
\State{Initialize $c_i = 0$ at the beginning of $\calP_i$.}
\State{Additive error $\beta = \frac{2i \cdot \Delta_f \kappa^i \log(\log(1/\eta)/\delta) \log(1/\eta)}{\eps_1}$}
\State{$\tilde P_i \gets \tilde \bA_i(\bz - \bz')$} \Comment{For a fixed input, the \textit{cached} estimate is re-used.}
\State{$\tilde Q_i \gets \EstLevel(i-1, \bA_{i-1}(\bz' + \bq))$}
\State{Let $\calE = \tilde P_i + \tilde Q_i - \kappa^{i+1} \cdot \calA_i - \beta$.}
\If{$c_i \leq B \cdot L_i$}
\If{$\calE < 0$}
\State{\Return $\bot$ }
\Else  
\State{$c_i \gets c_i + 1$}
\State{\Return $\top$}

\EndIf

\Else
\State{\Return $\bot$}
\EndIf

\end{algorithmic}
\end{algorithm}

\paragraph{Utility Analysis.} We now justify the correctness guarantees of our algorithm. We begin by stating the accuracy guarantee of each $\tilde P_i$, which produces an estimate for $f(\bz - \bz')$.

\begin{lemma}
Let $\bz'$ be a fixed iterate vector in active block $\calP_i$. Suppose that $\tilde P_i$ is computed with an $(\eps_1, \delta_1)$-DP sketch $\bA_i$ which is correct for $\O{\log m}$ adaptive updates, where $m = \poly(n)$. Then, with high probability, 

\begin{align*}
    (1-\rho) \cdot f(\bz - \bz') -\frac{2 \log\left( \frac{\log(1/\eta)}{\delta}\right) \log(1/\eta)  \Delta_f}{\eps_1}\leq \tilde P_i \leq (1+\rho) \cdot f(\bz- \bz') + \frac{2 \log \left(\frac{\log(1/\eta)}{\delta}\right)\log(1/\eta) \Delta_f}{\eps_1}. 
\end{align*}
\end{lemma}

\begin{proof}
The claim follows since $\bA_i$ is precisely a sketch for $f$ obtained by applying \Cref{thm:approximation:alg:private} to obtain an $(\eps_1, \delta_1)$-DP algorithm for $f$.
\end{proof}

\begin{lemma}\label{lem:accuracy:estimates}
 Let $\bz'$ be the fixed iterate in active block $\calP_i$. With high probability, for each level $i \in [H]$,  $\tilde P_i + \tilde Q_i$ satisfies
\begin{align*}
    \tilde P_i + \tilde Q_i \geq (1-\rho) \cdot f(\bz - \bz') + f(\bz' + \bq) - 2i \cdot \kappa^i \frac{\log\left(\frac{\log(1/\eta)}{\delta} \right)\log(1/\eta) \Delta_f}{\eps_1}  
\end{align*}

and \begin{align*}
    \tilde P_i + \tilde Q_i \leq (1+\rho)\cdot f(\bz - \bz') +\kappa^{i} \cdot f(\bz' + \bq) + 2i \cdot \kappa^i \frac{\log\left(\frac{\log(1/\eta)}{\delta} \right)\log(1/\eta) \Delta_f}{\eps_1}.
\end{align*}
\end{lemma}

\begin{proof}

First, consider the estimate of $\EstLevel$ at level $i=1$. In this case, $\tilde Q_1$ is an $(\eps_1,\delta_1)$-DP sketch via \Cref{thm:approximation:alg:private} and $\tilde P_1 = 0$, so $\tilde P_1 + \tilde Q_1$ satisfies 

\[(1-\rho) f(\bz' + \bq) - \frac{2\Delta_f \log(\log(1/\eta)/\delta) \log(1/\eta)}{\eps_1} \leq \tilde Q_1  \]
and 
\[\tilde Q_1 \leq (1+\rho) f(\bz' + \bq) + \frac{2\Delta_f \log(\log(1/\eta)/\delta)\log(1/\eta)}{\eps_1}\]

If $\tilde P_1 + \tilde Q_1 \in \left[f(\bz + \bq) - \beta, \kappa \cdot f(\bz + \bq) + \beta  \right]$, then the algorithm returns $\tilde P_1 + \tilde Q_1$ for \EstLevel in level $i = 1$. Otherwise, the algorithm returns the estimate of $\calA_1$, which also satisfies 

\begin{align*}
    \calA_1 \geq (1-\rho) \cdot f(\bz + \bq) - \frac{2\Delta_f \log(\log(1/\eta)/\delta) \log(1/\eta)}{\eps_1} 
\end{align*}
and 
\begin{align*}
    \calA_1 \leq (1+\rho) \cdot f(\bz + \bq) + \frac{2\Delta_f \log(\log(1/\eta)/\delta) \log(1/\eta)}{\eps_1}
\end{align*}

In either case, the additive error due to the estimate of $\EstLevel$ in level $i = 1$ is $\frac{2\Delta_f \log(\log(1/\eta)/\delta)\log(1/\eta)}{\eps_1}$. Now, suppose that $\tilde Q_{i-1}$ produces an estimate of $f(\bz' + \bq)$ up to multiplicative error $\kappa^{i-1}$ and additive error $\frac{2(i-1) \cdot \kappa^{i-1} \Delta_f \log(\log(1/\eta)/\delta)\log(1/\eta)}{\eps_1}$. In level $i$, $\tilde P_i$ is an $(\eps_1, \delta_1)$-DP sketch satisfying 

\begin{align*}
    \tilde P_i \geq (1-\rho)f(\bz -\bz') - \frac{2\Delta_f \log(\log(1/\eta)/\delta)\log(1/\eta)}{\eps_1} 
\end{align*}

and 

\begin{align*}
    \tilde P_i \leq (1+\rho) f(\bz - \bz') + \frac{2\Delta_f \log(\log(1/\eta)/\delta)\log(1/\eta)}{\eps_1}
\end{align*}

Recall that \PrivateCheck checks whether $\tilde P_i + \tilde Q_i$ satisfies the inequalities
\begin{align*}
   \tilde P_i + \tilde Q_i \geq  (1-\rho)f(\bz - \bz') + f(\bz' + \bq) -\frac{2i\cdot \kappa^i \cdot \Delta_f \log(\log(1/\eta)/\delta)\log(1/\eta)}{\eps_1}
\end{align*} 

and 
\begin{align*}
   \tilde P_i + \tilde Q_i \leq (1+\rho) f(\bz-\bz') + \kappa^{i}\cdot f(\bz' + \bq) + \frac{2i \cdot \kappa^i \cdot \Delta_f \log(\log(1/\eta)/\delta)\log(1/\eta)}{\eps_1}.
\end{align*}

 If the condition is met, then the induction step follows immediately. Otherwise, $\calA_i$ returns an estimate with multiplicative error $(1+\alpha)$ and additive error $\frac{2\Delta_f \log(\log(1/\eta)/\delta)\log(1/\eta)}{\eps_1}$, as desired. 
\end{proof}

The next claim establishes the most important property of the construction: namely, the number of times that $\tilde P_i + \tilde Q_i$ is not an accurate estimate of the underlying statistic $f(\bz + \bq)$ is bounded by $\O{\log m}$, over the entire stream of length $m$. This allows us to argue that the total number of re-computations, and thus private releases, is small, enabling both the privacy and adversarial robustness guarantees of the algorithm.

\begin{lemma}[\cite{GribelyukLWYZ26a}]\label{lem:bounded:iterations:triangle}
    Suppose $f$ is a function that, on a stream of length $m = \poly(n)$, takes values in $\left[\frac{1}{\poly(m)} \ , \ \poly(m) \right]$. Let $L_i$ be the number of times that $\bz'$ is updated at level $i \in [H]$. Then, with high probability, $L_i \leq \O{\log m}$ for all $i \in [H]$ at all times in the stream.
\end{lemma}

For completeness, we include the complete proof of this lemma for our particular setting of parameters.

\begin{proof}
    Conditioned on the correctness of sketches, by \Cref{lem:accuracy:estimates} we have that the estimates $\tilde P_i$ and $\tilde Q_i$ satisfy

    \begin{align*}
        \tilde P_i + \tilde Q_i \geq f(\bz + \bq) - \frac{2i \cdot \kappa^i \cdot \Delta_f \log(1/\delta)\log(1/\eta)}{\eps_1}
    \end{align*}
    \begin{align*}
         \tilde P_i + \tilde Q_i \leq (1+\rho)f(\bz - \bz') + \kappa^i \cdot f(\bz' + \bq)  + \frac{2i\cdot \kappa^i \cdot \Delta_f \log(1/\delta)\log(1/\eta)}{\eps_1} 
    \end{align*}

    To slightly simplify notation, we assume that $\delta$ represents the quantity $\delta/\log(1/\eta)$ in the additive error terms. This does not affect the analysis for this lemma.

    Also, $\calA_i$ produces an estimate for $f(\bz + \bq)$ such that 

    \[(1-\rho) f(\bz + \bq) - \frac{2\Delta_f\log(1/\delta)\log(1/\eta)}{\eps_1}\leq \calA_i\]
    and 
    \[ \calA_i \leq (1+\rho) f(\bz + \bq) + \frac{2\Delta_f\log(1/\delta)\log(1/\eta)}{\eps_1}.\]
    Conditioned on the event that the additive error of $\tilde P_i + \tilde Q_i $ is bounded by $\sigma_{\max} =  \frac{2i \cdot \kappa^i \cdot \Delta_f \log(1/\delta)\log(1/\eta)}{\eps_1}$ by \Cref{thm:approximation:alg:private}, and let $\beta = \frac{2i\Delta_f \log(1/\delta)\log(1/\eta)}{\eps_1} \cdot \kappa^{i+1}$.
    Thus, if the comparison step satisfies $\tilde P_i + \tilde Q_i - \kappa^{i+1} \calA_i - \beta >0$, this means that $\tilde P_i +\tilde Q_i$ satisfies 

\begin{align*}
  \tilde P_i + \tilde Q_i \geq   \beta - \sigma_{\max} + \kappa^{i+1} \cdot (1-\rho) f(\bz + \bq) 
\end{align*}
and 
\begin{align*}
    \tilde P_i + \tilde Q_i \leq (1+\rho) f(\bz - \bz') + \kappa^i \cdot f(\bz' + \bq)
\end{align*}

By rearranging the inequality above, it follows that 

\[f(\bz - \bz') + f(\bz' + \bq) \geq \kappa\cdot (1-\rho) f(\bz + \bq) + (1-\rho) (\beta - \sigma_{\max})\]

Now, recall that since $f$ is symmetric and satisfies the $\gamma$-approximate triangle inequality, we have that $f(\bz' + \bq) \leq \gamma \cdot \Big(f(\bz' - \bz) + f(\bz + \bq) \Big)$. By substituting into the inequality above, we obtain

\begin{align*}
    &(1+\gamma) \cdot f(\bz - \bz') + \gamma \cdot f(\bz + \bq) \\ & \geq \kappa \cdot (1-\rho)  f(\bz + \bq) + (1-\rho)(\beta - \sigma_{\max})
\end{align*}

Finally, let $\bz'' = -\bq$ be the new iterate vector. Then,

\begin{align*}
    f(\bz - \bz'') \leq \frac{1+\gamma}{\kappa \cdot (1-2\rho) - \gamma } f(\bz - \bz') - \frac{(1-\rho) (\beta -\sigma_{\max})}{\kappa \cdot (1-2\rho) - \gamma}
\end{align*}

so by setting $\kappa > \frac{1+2\gamma}{1-2\rho}$, we conclude that the potential decreases by an $\O{1}$-factor each time that the estimate is not accurate, as $\beta > \sigma_{\max}$. Since $f(\bz) \leq \poly(m)$, it follows that the number of updates to $\bz'$ is bounded by $L_i \leq \O{\log m}$.
\end{proof}

\paragraph{Privacy Analysis.} We now analyze the privacy guarantees of our algorithm for functions satisfying approximate triangle inequality. For each active block $\calP_i$ in level $i \in [H]$, let $\calT_i$ denote the transcript of symbols $\{\bot, \top\}^*$, where $\bot$ denotes that the private comparison returns YES and $\top$ denotes NO otherwise. Suppose $\top$ is returned at most $K$ times throughout the stream of length $m = \poly(n)$. Then, we show that each intermediate computation is private by induction on the level $i \in [H]$ of the tree. Concretely, observe that $P_2$ and $Q_1$ are $(\eps_1,\delta_1)$-DP, and the corresponding corrector sketch $\calA_2$ is also $(\eps_1,\delta_1)$-DP. By invoking the \textit{target charging technique}, we will argue that $Q_2$ is itself $(\eps_1 \cdot K, \delta_1 |I_c| + e^{-K})$-DP, where $I_c$ denotes the \textit{window} of the stream which serves as input to the sketch $Q_1$. The following lemmas will proceed from the inductive step, conditioning on the outputs of levels $1, \ldots, i-1$: in particular, we suppose that the recursive estimate $\tilde Q_i$ is $(\frac{\eps(i-1)}{H}, \frac{\delta(i-1)}{H})$-DP for some fixed level $i \in [H]$, and $\tilde Q_i$ is publicly known. We then show that the transcript of estimates produced by all $\EstLevel$ calls at levels $\leq i$ is $(\frac{\eps \cdot i }{H}, \frac{\delta \cdot i}{H})$-DP.

\begin{lemma}[Threshold privacy]\label{lem:threshold:privacy}
    Fix level $i \in [H]$, and let $\calP_i$ denote the active block. For each time $t$ when $\calP_i$ is active, the transcript $\calT_{\leq i}^{(t)}$ is $\left(\frac{\eps \cdot i}{2H}, \frac{\delta \cdot i}{2H} \right)$-differentially private.
\end{lemma}

\begin{proof}
    First, recall that  $\PrivateCheck(i, \bA_i \bz)$ evaluates a linear combination of the sketches $\tilde P_i, \tilde Q_i$ and $\kappa^{i+1} \cdot \calA_i$, where $\tilde P_i$ is $(\eps_1, \delta_1)$-DP, $\tilde Q_i$ is $(\frac{\eps(i-1)}{H}, \frac{\delta(i-1)}{H})$-DP and has already been released to the privacy adversary, and $\calA_i$ is $(\eps_1,\delta_1)$-DP. Importantly, we emphasize that conditioned on the previous transcript, $\tilde Q_i$ is a public constant which does not incur new privacy cost when used in $\PrivateCheck(i, \bA_i \bz)$. 
    
    Thus, it suffices for us to account for the new privacy losses due to $\tilde P_i$ and $\calA_i$ in level $i$. To this end, note that the evaluation $\calE = \tilde P_i + \tilde Q_i - \kappa^{i+1} \cdot \calA_i$ is
$(2\eps_1, 2\delta_1)$-DP. By \Cref{lem:notprior:target}, the event $\{\calE > 0\}$ in \PrivateCheck is a $q$-target for $(2\eps_1, 2\delta_1)$-DP with $q = \frac{1}{e^{2\eps_1} + 1}$. Now, recall that the iterate $\bz'$ in the active block $\calP_i$ is updated if and only if $\PrivateCheck(i, \bA_i \bz)$ returns $\top$. Also, by construction, we know that the algorithm allows $\bz'$ to be updated at most $L_i \leq \O{\log m}$ times throughout the stream. As there are a total of $B$ child blocks which compare their estimates against $\calA_i(\bz + \bq)$, it follows that the target is hit at most $L_i \cdot B$ times.

We now perform the accounting with respect to the fixed challenge update
$u$. By \Cref{lem:adaptive:target}, level-$i$ call $c$ contributes privacy loss for this challenge only
if $u\in I_c$, where $I_c$ is the stream window on which the fresh
evaluation in call $c$ depends. If $u\notin I_c$, then conditional on the
previous public transcript the input to that call is identical under the
two neighboring executions, and the call incurs no privacy loss with
respect to $u$.

Now, recall that the algorithm deterministically enforces a cap of at most $L_i$ target
hits in each level-$i$ block. Also, an update $u$ belongs to the
active level-$i$ window only until the next level-$(i+1)$ event. Hence,
among the level-$i$ blocks whose active windows contain $u$, there are at
most $B+1$ such blocks. It follows that
\[
    \tau_{\top,i}(u)
    \leq
    (B+1)L_i.
\]

Applying \Cref{lem:adaptive:target} to all level-$i$ calls involving $u$, except with probability $ \delta_{\mathrm{TC},i}
    =
    \exp\left(
        -\frac{\zeta^2\tau_{\top,i}(u)}
        {2(1+\zeta)}  \right),$
the number of fresh private test samples that must be charged is at most
$\frac{(1+\zeta)\tau_{\top,i}(u)}{q}$.
Therefore, recalling that $\eps_1 := \frac{\eps}{100LBH}$ and applying the TCT analysis with \ConditionalRelease, the total privacy loss over the entire transcript $\calT_i$ is bounded by \[\eps_{\textrm{transcript}} = \frac{L_i \cdot (B+1)}{q} \cdot \eps_1 \leq \frac{\eps}{2H}\]

Finally, we analyze the approximate-DP parameter. Observe that each private comparison involving $u$ incurs approximate-DP failure probability $2\delta_1$. Therefore, the additional approximate-DP cost is

\[\delta_{\textrm{transcript}}\leq \sum_{\substack{\textrm{level } i \textrm{ call } c \\ u \in I_c}} 2\delta_1 + \delta_{\textrm{TC}, i}\]

Therefore, we obtain that the set of transcripts $\calT_{\leq i}$ released by levels $1, \cdots , i$ satisfy $(\frac{\eps i}{2H}, \delta')$-DP, where \[\delta' = \sum_{\substack{\textrm{calls } c \textrm{ in level } \leq i \\ u \in I_c}} 2\delta_1 + \sum_{k = 1}^i \delta_{\textrm{TC}, k}\]

   Since any update $u$ participates in at most $2m H$ calls over the entire recursion, we set $\delta_1 < \frac{\delta}{8 m H}$ and observe that $\delta_{TC, k} \leq \frac{\delta}{4H}$ for every $k \in [H]$. This ensures that the total approximate-DP failure probability for $\calT_{\leq i}$ is at most $\frac{\delta \cdot i}{2H}$ overall, as desired.
\end{proof}

\begin{remark}
    Let $\calP_i$ be the active block in level $i \in [H]$. The sequence of iterate vectors $(\bz_1', \ldots , \bz'_L)$ maintained by $\calP_i$ in \Cref{alg:est:level:general:triangle:intro} is deterministic given the transcript $\calT_i$. In particular, the input to the recursion at the next level $\calP_{i-1}$ is determined by the threshold update times.
\end{remark}

\begin{lemma}[Privacy of transcript]\label{lem:transcript:privacy}
For each level $i \in [H]$, the full transcript produced by $\EstLevel(i, \bA_i \bz)$ (including all retry comparisons and final released estimates) satisfies $\left(\frac{\eps \cdot i}{H}, \frac{\delta \cdot i }{H}\right)$-DP.
\end{lemma}
\begin{proof}

By the analysis in \Cref{lem:threshold:privacy}, we know that conditioned on public transcripts $\calT_{\leq i-1}$, the privacy cost of the non-release transcript $\calT_i$ is $\left(\frac{\eps}{2H}, \frac{\delta}{2H}\right)$. Now, we consider the release phase of the algorithm. Specifically, once the comparison results in $\top$, the algorithm will release the current estimate of the corrector $\calA_i$, and a fresh estimate $\tilde P_i + \tilde Q_i$ will be released in the next time-step. For the new private release of $\tilde P_i$, note that the current iterate $\bz'$ is deterministically defined by the DP transcript $\calT_i$ and the stream suffix, so determining $\bz'$ does not incur additional privacy cost. Moreover, the sensitivity of updates in $\bz' \gets - \bq$ is exactly the same as in the actual input stream $\bz + \bq$. Also, recall that the total number of releases $\tau_{rel} \leq L_i \cdot B$, as enforced by the algorithm. Since $\tilde P_i$ is $(\eps_1, \delta_1)$-DP and $\calA_i$ is $(\eps_1, \delta_1)$-DP, it follows that the release portion of the algorithm is $(\frac{\eps}{2H}, \frac{\delta}{2H})$-DP as well. Finally, by \Cref{lem:adaptive:target}, we conclude that the set of transcripts of private comparisons and releases in levels $1, \ldots, i$ is $\left(\frac{\eps \cdot i}{H}, \frac{\delta \cdot i}{H}\right)$-DP, as claimed.

\end{proof}

In the next theorem, we summarize the privacy and accuracy guarantees of our algorithmic framework for turnstile streams, which applies to any symmetric function $f$ which admits a linear sketch in the oblivious non-private streaming setting and has small sensitivity. 

\thmgeneralframework*
\begin{proof}
We argue the robustness, privacy, and space guarantees of the algorithm separately below. The proof of robustness follows the same argument as in \cite{GribelyukLWYZ26a}, which we show here for completeness. 

\paragraph{Robustness.} 

First, we note that if a randomized adversary succeeds in breaking the guarantees of the algorithm with high probability, then by averaging, there exists a fixing of the random bits such that that deterministic adversary also breaks the algorithm. Thus, we may assume that the adversary is deterministic without loss of generality. 

Next, we consider the adaptive interactions of the adversary with the corrector sketch at each level $i \in [H]$. In particular, for each query $\bq$, the algorithm checks whether $\tilde P_i + \tilde Q_i$ is close to the corrector's estimate $\calA_i$ in order to decide whether to update the iterate $\bz'$. Therefore, the sequence of interactions with the sketch produces a transcript of symbols $\{\bot, \top\}$, where $\bot$ means that the estimator is accurate and $\bz'$ is not updated, while $\top$ denotes that the iterate is updated to $\bz' \gets -\bq$. Note that the latter outcome will cause the algorithm to maintain $\bA_{i-1}\bz'$ in the next level, and $\bA_i$ will release an estimate $\calA_i$ for the current query using $C_1 \log n$ bits for some $C_1 > 0$, but not other information about $\bA_i$ is revealed to the adversary. By \Cref{lem:bounded:iterations:triangle}, we have that $\bz'$ is updated at most $L \leq \O{\log m}$ times in each of the $B$ child blocks. Then, the adversary may induce at most $\binom{m}{L \cdot B} \cdot 2^{C_1 L \cdot B \log n}$ possible input streams. Since the adversary is deterministic, each input stream is determined by a single transcript defined above. So, by applying the sketch-switching technique with $\lambda = \O{B \cdot L}$ independent sketches for each $\bA_i$, we can ensure that the corrector sketch $\bA_i$ is accurate with probability $1-\frac{1}{(nm)^4} \cdot \eta$; this small failure probability will facilitate a union bound over all sketches in the tree. Similarly, we track the adaptive interactions with the estimator sketches in each level $i \in [H]$. Recall that the estimator computes $\tilde P_i + \tilde Q_i$, and we will focus on the robustness of the sketch computing $\tilde P_i$ (the robustness for $\tilde Q_i$ will follow by induction). As before,
the number of adaptive interactions with $\tilde P_i$ is precisely bounded by the number of updates to $\bz'$ which is $L \leq \O{\log m}$. Again, by applying the sketch-switching technique within $\bA_i$ with $\lambda = \O{B \cdot L}$ independent sketches, we guarantee that the sketch $\tilde P_i$ is accurate with probability $1-\eta \cdot \frac{1}{(nm)^4}$. Finally,   by \Cref{lem:accuracy:estimates} and \Cref{lem:bounded:iterations:triangle}, it follows that the algorithm outputs estimates with $\kappa^{H+1}$ multiplicative error and $\kappa^H \cdot H \cdot \O{\frac{\Delta_f \log(\log\left(1/\eta \right)/\delta) \log(1/\eta)}{\eps_1}} $ additive error, where $\eps_1 = \frac{\eps}{100L \cdot B \cdot H}$; by a union bound over all sketches in the hierarchy, we conclude that the algorithm satisfies this accuracy guarantee with probability $1-\eta$.

    \paragraph{Privacy.}  First, we note that each estimate produced by $\bA_i$ is computed with fresh randomness, as we apply sketch-switching for robustness. Recall that by \Cref{lem:transcript:privacy}, we have that the full transcript of all released estimates and comparisons of $\EstLevel$ for levels $1, \ldots, i$ is $\left(\frac{\eps \cdot i}{H} , \frac{\delta \cdot i}{H}\right)$-DP. Crucially, each stream update $u_t$ participates in at most $B \cdot H$ blocks of the recursive tree, and the update rule $\bz' \gets -\bq$ maintains the sensitivity of updates in $\bq$. Therefore, it follows that at any time $t \in [m]$, the transcript of all comparisons and released estimates over the entire hierarchy $\EstLevel(H, \bA_H \bz)$ is $(\eps, \delta)$-DP, as desired.
    
    \paragraph{Space Complexity.} Finally, we analyze the total space required by the algorithm. Recall that the algorithm maintains a $B$-ary tree of height $H$ over the stream of length $m = \poly(n)$, such that each node in level $i$ has $B$ children. Each sketch is $(1+\rho)$-accurate and has failure probability $\eta'$, so that $\log\left(\frac{1}{\eta'}\right) \leq \O{\log(\frac{1}{\eta}) \cdot \log n}$. By \Cref{lem:bounded:iterations:triangle}, we know that $L \leq \O{\log m}= \O{\log n}$ with high probability, conditioned on the correctness of the sketches. Since we need $B^H \geq m$ and $B \geq L$, we can set $B = n^{o(1)}$ and $H = \omega(1)$, so that

    \[\lambda = B \cdot L = \O{n^{o(1)} \cdot \log n}\]

    Concretely, for a fixed height $c = \omega(1)$, set $B = m^{1/c}$. This implies that the multiplicative error is $\kappa^{c+1}$ and additive error is $\kappa^{c} \cdot m^{1/c}\cdot \O{\frac{c \cdot \Delta_f \log(\log(1/\eta)/\delta) \log(1/\eta) \log m}{\eps}}$.
    Let $S(\rho', n)$ denote the space complexity of estimating $f$ up to $(1+\rho)$-accuracy and constant failure probability. Since the algorithm stores \textit{one} instance $\bA_i$ in each of the $H$ levels at any time, it follows that the total space is $H \cdot \lambda \cdot S(\rho', n) \cdot \log\left(\frac{1}{\eta} \right) \log n = S\left(\frac{\rho \eps}{\log(1/\eta)\cdot \log(\log(1/\eta)/\delta)}, n\right) \cdot n^{o(1)} \log^2 n \log \left(\frac{1}{\eta}\right) \cdot H$ bits overall.
\end{proof}

\section{Applications}

We now show several applications of \Cref{thm:main}, beginning with $L_p$ norm estimation for $p \geq 1$. By raising the error parameters $(\alpha, \beta)$ to the $p$-th powers, we can obtain corresponding robust and private algorithms for $F_p$ moments as well.

\paragraph{$L_p$ norms and $F_p$ moments.}
Recall that for any $p \geq 1$, $L_p$ norms satisfy the triangle inequality:

\[\textrm{For any } \bx, \by, \bz \in \mathbb{R}^n, \ \|\bx - \bz \|_p \leq \|\bx - \by\|_p + \|\by - \bz\|_p\]

Moreover, by \Cref{lem:sensitivity:Lp} we have $\Delta_{L_p} = 1$ for all $p \geq 1$. Thus, we obtain the following theorem by combining standard $L_p$ sketches of \Cref{thm:obliv:small:fp} and \Cref{thm:lp:est:big} with our privatization in \Cref{thm:main}.\footnote{Here, $\beta = \tO{n^{o(1)}}$ hides factors of $\frac{1}{\eps}, \log(1/\delta), \log(1/\eta)$ and $\log n$.}

\begin{theorem}[Private and Robust $L_p$ norms for $p \geq 1$]\label{thm:priv:robust:lp}
    Given privacy parameters $\eps >0$ and $\delta > 2^{-m}$, accuracy parameters $\alpha \geq \omega(1)$ and $\beta = \tO{n^{o(1)}}$ and failure probability $\gamma >0$, there exists an adversarially robust insertion-deletion streaming algorithm on a stream of length $m$ which satisfies the following:

    \begin{enumerate}
        \item \textbf{Accuracy:} With probability $1-\gamma$, the algorithm returns an estimate with $\omega(1)$ multiplicative error and $\tO{n^{o(1)}}$ additive error at each time $t \in [m]$.
        \item \textbf{Privacy:} The output transcript returned by the algorithm satisfies $(\eps, \delta)$ event-level differential privacy in the adaptive continual release model.
    \end{enumerate}

    For $p > 2$, the algorithm uses $\tO{n^{1-2/p + o(1)}}$ bits of space; for $p \in [1, 2]$, the algorithm uses $\tO{n^{o(1)}}$ bits of space.
\end{theorem}

Similarly, note that for $p < 1$ we have $\|\bx - \bz\|_p^p \leq \|\bx - \by\|_p^p + \|\by - \bz\|_p^p$ for any vectors $\bx, \by, \bz \in \mathbb{R}^n$, and $\Delta_{F_p} = 1$. Thus, we obtain the following corollary of our framework by starting with the standard $F_p$ sketches from \Cref{thm:obliv:small:fp}.

\begin{theorem}[Private and Robust $F_p$ moments for $p \leq 1$]\label{thm:priv:robust:Fp}
    Given privacy parameters $\eps >0$ and $\delta > 2^{-m}$, accuracy parameters $\alpha \geq \omega(1)$ and $\beta = \tO{n^{o(1)}}$, and failure probability $\gamma > 0$, there exists an adversarially robust insertion-deletion streaming algorithm on a stream of length $m$ which satisfies the following:

    \begin{enumerate}
        \item \textbf{Accuracy:} With probability $1-\gamma$, the algorithm returns an estimate with $\alpha = \O{\log n}$ multiplicative error and $\beta = n^{o(1)}$ additive error at each time $t \in [m]$.
        \item \textbf{Privacy: } The output transcript of the algorithm is $(\eps, \delta)$ event-level DP in the adaptive continual release model.
    \end{enumerate}

        For streams of length $m = \poly(n)$, the algorithm uses $\poly\left( \frac{1}{\eps} , \log\left(\frac{1}{\delta}\right), \log\left(\frac{1}{\gamma}\right), \log n, n^{o(1)} \right)$ bits of space.
\end{theorem}

\paragraph{Bernstein functions.}
Next, we consider the class of functions of the form $\|\bx\|_g= \sum_{i \in [n]} g(x_i)$, where $g:\mathbb{R}^+ \rightarrow \mathbb{R}$ satisfies $g(t) = f(t^2)$ for some Bernstein function $f$ and $f(0) = 0$.

\begin{definition}[Bernstein function]
    A function $f:\mathbb{R}^+ \rightarrow \mathbb{R}$ is called a Bernstein function if $f \in C^{\infty}(\mathbb{R}^+)$ and its derivative $f'$ is completely monotone. Namely, for all $n \in \mathbb{N}$ and $x > 0$, 

    \[(-1)^n f^{(n+1)}(x) \geq 0\]
\end{definition}

Let $f(x)$ be a Bernstein function satisfying $f(0) = 0$. The following lemma from \cite{GribelyukLWYZ26a} shows that any function $g$ where $g(t) = f(t^2)$ has an approximate triangle inequality with $\gamma = 2$. 

\begin{lemma}[\cite{GribelyukLWYZ26a}]
    Suppose $g(t)= f(t^2)$ for some Bernstein function $f$ and $f(0) = 0$. Then, for any $x, y \in \mathbb{R}$, $g(x + y) \leq 2 \left(g(x) + g(y)\right)$.
\end{lemma}

The work of \cite{BCWY16} showed that any function $g$ which is \textit{slow-jumping}, \textit{slow-dropping}, and \textit{predictable} admits a one-pass turnstile streaming algorithm in the non-adaptive setting. While we will not describe these properties in detail here\footnote{We refer the reader to the work of \cite{BCWY16} for more details.}, we remark that functions $\|\bx\|_g$ satisfy these necessary conditions and admit $\poly\left(\frac{1}{\alpha}, \log n \right)$ space linear sketches in the non-robust turnstile streaming model.

\begin{lemma}[Stated in \cite{GribelyukLWYZ26a}]\label{lem:g:sum}
    Given a function $g:\mathbb{R}^{+} \rightarrow \mathbb{R}$ where $g(x) = f(x^2)$ for some Bernstein function $f$, there exists a one-pass non-robust turnstile streaming algorithm that, with high probability, outputs a $(1\pm \alpha)$-approximation to $\|\bx\|_g$ using space $\poly\left( \frac{1}{\alpha}, \log n \right)$.
\end{lemma}


    

By combining \Cref{thm:approximation:alg:private} with the non-private sketch in \Cref{lem:g:sum}, we obtain the following theorem. 

\begin{theorem}[Private and Robust $\|\bx\|_g$ Estimation]\label{thm:priv:robust:bern}
Let $g: \mathbb{R}^ \rightarrow \mathbb{R}$ be a function such that $g(x) = f(x^2)$ for some Bernstein function $f$. Furthermore, suppose $g$ has global sensitivity $\Delta_g$. Then, for any privacy parameters $\eps >0$ and $\delta > 2^{-m}$, accuracy parameters $\alpha \geq \omega(1)$ and $\beta = \tO{n^{o(1)}} \cdot \Delta_g$, and failure probability $\gamma > 0$, there exists an adversarially robust insertion-deletion streaming algorithm on a stream of length $m$ which satisfies the following:

    \begin{enumerate}
        \item \textbf{Accuracy:} With probability $1-\gamma$, the algorithm returns an estimate for $\|\bx\|_g$ with any $\alpha \geq \omega(1)$ multiplicative error and $\beta = n^{o(1)}$ additive error at each time $t \in [m]$.
        \item \textbf{Privacy: } The output transcript of the algorithm is $(\eps, \delta)$ event-level DP in the adaptive continual release model.
    \end{enumerate}

        For streams of length $m = \poly(n)$, the algorithm uses $\poly\left( \frac{1}{\eps},  \log\left(\frac{1}{\delta}\right), \log\left(\frac{1}{\gamma}\right), \log n, n^{o(1)} \right)$ bits of space.
\end{theorem}

\section{Conclusion and Future Directions}
In this work, we present the first adaptively robust algorithms which are event-level differentially private in the turnstile streaming setting and achieve sublinear space and sublinear additive error. Our algorithmic framework applies broadly to a large class of functions which satisfy an approximate triangle inequality and admit a classical linear sketch. In fact, our private and robust algorithm already achieves nearly-optimal space for $L_p$ norm estimation for $p > 2$, even compared with the classical streaming setting. 

We conclude with several open questions which we believe would be exciting avenues for future research. First, a natural extension of our work would be to explore whether one can design a private and robust algorithm with $\polylog(n)$ multiplicative and additive errors, as well as $\polylog(n)$ space. This would show that there is no cost to enforcing both properties simultaneously, up to polylogarithmic factors in the space and error. Additionally, while the work of \cite{aamandCS26} gave an event-level DP algorithm for $F_2$ estimation which achieves $(1+\rho)$ multiplicative error, the best known event-level DP $F_0$ algorithm can only return estimates with $\polylog(n)$ multiplicative error. As such, an exciting direction is to determine the tight error trade-offs for private $F_0$ estimation under insertions and deletions. This may involve developing new algorithmic tools or lower bound techniques which will expand the frontier for differential privacy under continual observation.

\subsection*{AI Disclosure}

We used generative AI tools for creating Table 1, which summarizes related works, as well as for minor copyediting.
We have not used generative AI tools to come up with any of the theoretical insights and algorithms, which are solely due to the authors. All of the writing, including exposition and proofs, is by the authors. We take responsibility for the final content of this work, including text, claims, or artifacts produced with the aid of generative AI.

\subsection*{Acknowledgments}

Edith Cohen was partially supported by the Israel Science Foundation (grant 1156/23). Elena Gribelyuk was partially supported by Huacheng Yu's NSF CAREER award CCF-2339942. Uri Stemmer was partially supported by the Israel Science Foundation (grant 1419/24) and the Blavatnik Research Foundation.

\bibliographystyle{alpha}
\bibliography{references}
\end{document}

%% file: preamble.tex
\pdfoutput=1
\usepackage[T1]{fontenc}
\usepackage{lmodern}
\usepackage{comment}
\usepackage{slantsc}
\usepackage[protrusion=true,expansion=true]{microtype}
\usepackage{breakcites}
\usepackage{amsmath,amssymb,amsfonts,amsthm, mathtools}
\usepackage{subcaption}
\usepackage{graphicx}
\usepackage{booktabs}
\usepackage{fullpage}
\usepackage{setspace}
\usepackage[backref=page]{hyperref}
\usepackage[nameinlink]{cleveref}
\usepackage{color}
\usepackage{wrapfig}
\usepackage{tikz}
\usetikzlibrary{decorations.pathreplacing,patterns}
\usepackage{algorithm}
\usepackage[noend]{algpseudocode}
\usepackage[framemethod=tikz]{mdframed}
\usepackage{xspace}
\usepackage{pgfplots}
\usepackage{framed}
\usepackage{thmtools}
\usepackage{thm-restate}
\usepackage{tabu}
\usepackage{fancyhdr}
\usepackage{placeins}
\usepackage{float}

\usepackage{tabularx}
\usepackage{booktabs}
\usepackage{array}
\pgfplotsset{compat=1.5}

\newtheorem{theorem}{Theorem}[section]
\newtheorem{corollary}[theorem]{Corollary}
\newtheorem{lemma}[theorem]{Lemma}
\newtheorem{proposition}[theorem]{Proposition}
\newtheorem{definition}[theorem]{Definition}
\newtheorem{remark}[theorem]{Remark}

\newenvironment{proofof}[1]{\begin{trivlist} \item {\bf Proof
#1:~~}}
  {\qed\end{trivlist}}

\newcommand{\namedref}[2]{\hyperref[#2]{#1~\ref*{#2}}}

\newcommand{\tablelab}[1]{\label{tab:#1}}

\def \EstLevel    {\mdef{\mathsf{EstLevel}}}
\def \PrivateCheck    {\mdef{\mathsf{PrivateCheck}}}
\def \MinSelect    {\mdef{\mathsf{MinSelect}}}

\def \ConditionalRelease    {\mdef{\mathsf{ConditionalRelease}}}
\def \NotPrior    {\mdef{\mathsf{NotPrior}}}

\renewcommand{\O}[1]{\ensuremath{\mathcal{O}\left(#1\right)}}
\newcommand{\tO}[1]{\ensuremath{\tilde{\mathcal{O}}\left(#1\right)}}
\newcommand{\eps}{\varepsilon}

\def \calA    {\mdef{\mathcal{A}}}

\def \calD    {\mdef{\mathcal{D}}}
\def \calE    {\mdef{\mathcal{E}}}

\def \calH    {\mdef{\mathcal{H}}}

\def \calP    {\mdef{\mathcal{P}}}

\def \calS    {\mdef{\mathcal{S}}}
\def \calT    {\mdef{\mathcal{T}}}

\def \calY    {\mdef{\mathcal{Y}}}

\def \bA    {\mdef{\mathbf{A}}}
\def \bB    {\mdef{\mathbf{B}}}
\def \bC    {\mdef{\mathbf{C}}}
\def \bD    {\mdef{\mathbf{D}}}
\def \bE    {\mdef{\mathbf{E}}}

\def \bq    {\mdef{\mathbf{q}}}

\def \bu    {\mdef{\mathbf{u}}}

\def \bx    {\mdef{\mathbf{x}}}
\def \by    {\mdef{\mathbf{y}}}
\def \bz    {\mdef{\mathbf{z}}}

\newcommand{\mdef}[1]{{\ensuremath{#1}}\xspace}  

\DeclareMathOperator*{\polylog}{polylog}
\DeclareMathOperator*{\poly}{poly}

\newcommand{\ignore}[1]{}

\usepackage{color-edits}
\addauthor[uri]{us}{orange}
\addauthor[edith]{ec}{purple}
\addauthor[elena]{eg}{teal}
\addauthor[jelani]{jn}{olive}

\makeatletter
\renewcommand*{\@fnsymbol}[1]{\textcolor{mahogany}{\ensuremath{\ifcase#1\or *\or \dagger\or \ddagger\or
 \mathsection\or \triangledown\or \mathparagraph\or \|\or **\or \dagger\dagger
   \or \ddagger\ddagger \else\@ctrerr\fi}}}
\makeatother

\providecommand{\email}[1]{\href{mailto:#1}{\nolinkurl{#1}\xspace}}

\definecolor{mahogany}{rgb}{0.75, 0.25, 0.0}
\definecolor{darkblue}{rgb}{0.0, 0.0, 0.55}
\definecolor{darkpastelgreen}{rgb}{0.01, 0.75, 0.24}
\definecolor{darkgreen}{rgb}{0.0, 0.2, 0.13}
\definecolor{darkgoldenrod}{rgb}{0.72, 0.53, 0.04}
\definecolor{darkred}{rgb}{0.55, 0.0, 0.0}
\definecolor{forestgreenweb}{rgb}{0.13, 0.55, 0.13}
\definecolor{greencss}{rgb}{0.0, 0.5, 0.0}
\definecolor{bleudefrance}{rgb}{0.19, 0.55, 0.91}
\definecolor{darkpastelpurple}{rgb}{0.59, 0.44, 0.84}
\definecolor{darkcerulean}{rgb}{0.03, 0.27, 0.49}

\hypersetup{
     colorlinks   = true,
     citecolor    = mahogany,
	 linkcolor	  = forestgreenweb
}

\fancypagestyle{pg}
{
\lhead{}
\rhead{}
\cfoot{--\ \thepage\ --}

}

\AtBeginDocument{%
  \DeclareFontShape{T1}{lmr}{m}{scit}{<->ssub*lmr/m/scsl}{}%
}